\documentclass[10pt,superscriptaddress,nofootinbib]{revtex4-2}
\usepackage{amsmath,amssymb,amsfonts,epsfig,graphicx,euscript}
\usepackage{graphicx}
\usepackage{xcolor}
\usepackage{lipsum}
\usepackage{amsmath,amssymb,amsfonts,amsthm}

\theoremstyle{plain}

\theoremstyle{definition}

\theoremstyle{remark}
\usepackage{braket}
\usepackage[font=small]{caption}
\usepackage[hidelinks]{hyperref}
\usepackage{url}

\begin{document}
	\hfill
	\vbox{
		\halign{#\hfill        \cr
			\cr
		}
	}
	\vspace{0.5cm}
	\begin{center}
		{ \Large{\textbf{Potential Energy in $T\bar{T}$-Deformed Holographic QCD-like Theories}}}
		\vspace*{1.2cm}
		\begin{center}
			{\bf  Monireh Ahmadpour$^{a,1}$, Hajar Ebrahim$^{a,2}$
			}\\%
			\vspace*{0.3cm}
			{\it {${}^a$Department of Physics, University of Tehran, North Karegar Avenue, Tehran 14395-547, Iran}}\\
			\vskip 5mm
			{\it {${}^1$ahmadpour.monireh@ut.ac.ir},  {${}^2$hebrahim@ut.ac.ir}  }
			\vspace*{0.5cm}
		\end{center}
    \end{center}
\bigskip

\begin{center}\label{abstract}
Abstract 
\end{center}
\hspace{\parindent}
We systematically investigate the effect of $T\bar{T}$ deformation on the potential energy of a static quark-antiquark pair in a non-conformal holographic QCD-like theory. In the first part of the paper, we implement the generalized $T\bar{T}$ deformation in the QCD-like theory by introducing the radial cutoff in the dual warped background. We derive the corresponding deformation operator for the non-conformal theory and show that in the limit where the non-conformality parameter vanishes, the standard holographic dictionary relating the deformation coupling to the radial cutoff is recovered. In the second part, we calculate the potential energy of a quark-antiquark pair in the presence of the deformation at zero and finite temperature, both analytically and numerically. The analytic result is derived in the small-deformation and low-temperature limits. Our results show that both temperature and deformation decrease the interquark potential energy. However, the deformation parameter has a more pronounced effect in the Coulombic regime of the potential, whereas thermal effects are more significant in the linearly confining regime. We also show that the numerical and analytical results are in good agreement within the range of validity of the perturbative expansions. Finally, by examining the interquark potential energy in the vicinity of the confinement-deconfinement transition, we show that, although $T\bar{T}$ deformation and temperature produce qualitatively similar effects on the potential, the deformation does not change the critical temperature of the transition.
\vspace*{0.7cm}
\tableofcontents
\flushbottom

\section{Introduction and Results}\label{sec1}

The study of the quark-antiquark potential in strongly coupled gauge theories is of fundamental importance for understanding how conformal symmetry is broken and how confinement emerges \cite{casalderrey2014gauge}. Traditionally, these phenomena have been investigated using approaches such as lattice QCD and effective field theories \cite{Bali2001}. However, the gauge/gravity correspondence provides a powerful framework for exploring nonperturbative aspects of strongly coupled gauge theories by relating their dynamics to those of classical gravitational theories in higher-dimensional spacetimes \cite{maldacena1999large,gubser1998gauge,witten1998anti,Witten:1998zw}. Within this framework, the models designed to capture different aspects of QCD in the nonperturbative regime are known as AdS/QCD models. These models are generally constructed using two complementary approaches: the bottom-up approach and the top-down approach. In the bottom-up approach, one constructs a phenomenological gravitational description guided by the known properties of QCD \cite{Karch_2006,Erlich:2005qh,DaRold:2005mxj,Gursoy:2007cb}. In contrast, the top-down approach starts from a well-defined string or supergravity theory and seeks gravitational backgrounds whose dual field theories reproduce essential features of QCD \cite{polchinski2000string,Karch:2002sh,Kruczenski:2003uq,Sakai:2004cn}. Among phenomenological models developed within the bottom-up framework, a notable example is the so-called soft-wall model. In this model, a background dilaton field or, in certain formulations, an exponential warp factor in the metric introduces an intrinsic mass scale and yields linear Regge trajectories for hadronic spectrum \cite{Karch_2006,Andreev_2006,Batell:2008zm,Gherghetta:2009ac,Gutsche:2012ez,Afonin:2023ppn}. 


A QCD-like theory is expected to exhibit a confinement-deconfinement transition at some critical temperature, whose nature and the underlying dynamics are still subjects of investigation. One way to probe confinement and the nonperturbative dynamics of QCD is through studying the interaction potential between a static quark-antiquark pair. At short distances, asymptotic freedom leads to a Coulomb-like interaction. However, at large separations, the potential shows a linearly rising behaviour which reflects confinement in the theory. Describing these two regimes within a unified framework remains a major challenge, and holography provides a powerful framework to investigate this problem from a dual gravitational perspective \cite{casalderrey2014gauge}. 

In the holographic dictionary, the expectation value of a Wilson loop is related to the on-shell action of a fundamental string worldsheet extending into the bulk gravitational geometry. For a sufficiently large rectangular Wilson loop, this prescription leads to the static quark-antiquark potential energy \cite{Maldacena_1998,Brandhuber1998}. The resulting potential is sensitive to the properties of the background geometry, and therefore serves as a probe of confinement, screening, and the effects of the deformations of the holographic background \cite{Maldacena_1998,Brandhuber1998,Brandhuber_1998,Chakraborty_2019,He:2010jv,anabalon2025quark}. 

In 2006, Andreev and Zakharov introduced a phenomenological model within the AdS/QCD framework to explain the static heavy-quark potential at zero temperature in  \cite{Andreev_2006}.  Subsequently, in \cite{Andreev_2007}, they extended their analysis to finite temperature by introducing a black hole background and studied the temperature dependence of the pseudo-potential. In particular, they studied the critical temperature associated with the transition between the confining and deconfined phases.  

In parallel, the $T\bar{T}$ deformation has attracted considerable attention as a solvable irrelevant deformation of two-dimensional quantum field theories \cite{zamolodchikov:2004expectation,smirnov:2017space,Cavaglia:2016oda,Jiang_2021}. In the holographic context, this deformation is argued to correspond to introducing a finite radial cutoff in the dual AdS geometry, thereby moving the holographic boundary inward and implementing a physical UV regulator \cite{McGough2018}. Motivated by this correspondence, various generalizations of the $T\bar{T}$ deformation have been proposed, including higher-dimensional theories, non-relativistic theories, theories with warped symmetries, and in the context of black-hole backgrounds \cite{Taylor:2018xcy,Hartman:2018tkw,Guica:2019nzm,Aharony:2018vux,chen:2021note,Poddar:2023ttbar}. 

Despite these developments, relatively little is known about the implementation of $T\bar{T}$-type deformation in holographic theories with intrinsically non-conformal backgrounds. In particular, it is interesting to investigate how such deformation operates in warped asymptotically AdS geometries, which are commonly used in holographic QCD models. In such geometries, conformal symmetry is explicitly broken by the warp factor in the gravity background metric. To pursue this question, we consider the holographic QCD model introduced in \cite{Andreev_2006,Andreev_2007}, which provides a framework for studying the interplay between non-conformality and $T\bar{T}$ deformation. This setup allows us to study how the deformation affects the interaction potential energy between a heavy quark-antiquark pair calculated in such theories. 


To this end, in the first part of this work, we investigate the structure of the generalized $T\bar{T}$ deformation in the holographic theory dual to the warped asymptotically AdS geometry. The theory involves two distinct scales: an intrinsic non-conformality scale (encoded in the warp factor of the bulk metric) and a deformation coupling (associated with a finite radial cutoff). We construct the holographic energy-momentum tensor from the on-shell gravitational action, following the Brown-York prescription \cite{Balasubramanian:1999re,Brown:1992br,de_Haro_2001}. In the finite-cutoff description, the deformed energy-momentum tensor is identified with the appropriately renormalized Brown-York tensor evaluated on the cutoff surface. This leads to a trace-flow relation that describes the renormalization group (RG) evolution of the theory under finite-cutoff conditions. 

To characterize the deformation operator, we use the higher-dimensional generalization of $T\bar{T}$ deformation denoted by $X_d$ \cite{Taylor:2018xcy,Hartman:2018tkw},
\begin{equation}\label{generalizedoperator}
	X_d = T^{\mu\nu} T_{\mu\nu} - \frac{1}{d-1} (T^\mu_{\ \mu})^2,
\end{equation}
where $d$ is the spacetime dimension of the theory on the radial cutoff. We evaluate this operator in our holographic background and show that both the energy-momentum tensor and the deformation operator remain finite and well-defined on the cutoff surface. Furthermore, we show that, despite the explicit contributions arising from the interplay between the trace anomaly induced by the non-conformality parameter and the finite radial cutoff, the standard holographic dictionary relating the radial cutoff, $z_c$, to the deformation coupling, $\lambda$, is recovered in the limit where the non-conformality parameter vanishes:
\begin{equation}
	\lambda = \frac{8\pi G_N^{(d+1)}}{2d R^{d-1}} z_c^d ~,
\end{equation}
where $R$ is the AdS radius. This result demonstrates that the generalized $T\bar{T}$ deformation defined in \eqref{generalizedoperator} can be consistently implemented in the present QCD-like holographic theory.


In the second part of the paper, we investigate how the generalized $T\bar{T}$ deformation affects the potential energy of a static quark-antiquark pair. To do so, we evaluate the rectangular Wilson loop in the warped background, at zero and finite temperature, in the presence of the finite radial cutoff. We first derive analytic expressions for the potential energy as a function of the interquark separation distance by performing perturbative calculations in the small-deformation and low-temperature regimes. The resulting potential energy is given as an expansion in dimensionless parameters constructed from the interquark separation distance, deformation parameter, and the non-conformal scale. To extend our analysis beyond the perturbative regime, we then perform a numerical evaluation of the potential over a wider range of interquark separation distances. A comparison between the analytic and numerical results shows good agreement within the regime of validity of the perturbative expansion.
 
We also check the interquark potential energy in the vicinity of the confinement-deconfinement transition proposed by \cite{Andreev_2007}, and examine whether the deformation shifts the critical temperature. 
 
Our main results are summarized as follows:
\begin{enumerate}
\item We have systematically derived the generalized $T\bar{T}$ deformation for the non-conformal holographic background considered in this paper. The model incorporates two distinct sources of non-conformality. The finite radial cutoff acts as a physical UV regulator for the boundary theory, and the soft-wall warp factor encodes confinement effects in the IR. We show that, despite the presence of an intrinsic non-conformality parameter and a scale introduced by the deformation coupling, the relation between the radial cutoff in the bulk gravity theory and the deformation coupling in the dual field theory can be recovered in the limit where the non-conformality parameter goes to zero.

%
\item The static quark-antiquark potential has been obtained in the presence of the generalized $T\bar{T}$ deformation. Our results show that both finite temperature and the deformation parameter reduce the potential. However, their effects are most significant in different regimes. At short separation distances between the quark and antiquark, where the potential exhibits Coulomb-like behaviour, the deformation parameter has a more pronounced impact. However, at large separation distances, where the potential is effectively linear, the temperature has the dominant effect. 
\item Both temperature and the deformation parameter shift the crossover separation distance between the Coulomb-like and linearly confining regimes toward larger interquark separations.
\item We have also investigated the behaviour of the quark-antiquark potential energy in the vicinity of the confinement-deconfinement transition. We find that the potential energy has no explicit dependence on the deformation parameter, but rather depends on it through the linear dependence on the interquark separation. Furthermore, our results show that the critical temperature of the transition is not modified by the deformation parameter.   
\item We obtain the potential energy of a heavy static quark-antiquark pair both numerically and analytically and find that the two are consistent within the range of validity of the analytical approximations.
\end{enumerate}

The remainder of the paper is organized as follows. In section \ref{sec2}, we briefly review the holographic QCD-like model and its dual background considered in this work. Section \ref{sec3} introduces the $T\bar{T}$ deformation in the holographic framework and its associated dictionary. We then extend this framework to non-conformal QCD-like theories by showing the validity of the deformation operator on the UV-cutoff surface in subsections \ref{subsec3-1} and \ref{subsec3-2}. In section \ref{sec4}, we provide a short review of the holographic description of the interquark potential in terms of the Wilson loop. We then present our analytical results for the static quark-antiquark potential at zero and finite temperature in subsections \ref{subsec4-1} and \ref{subsec4-2}, respectively, and investigate the corrections induced by the deformation parameter. In section \ref{sec5}, we discuss whether the deformation modifies the confinement/deconfinement transition temperature in QCD-like theories. Section \ref{sec6} is devoted to the numerical analysis of the interquark potential and a comparison with our analytical findings. Finally, we present our concluding remarks and future directions in section \ref{sec7}. Appendix \ref{app1} gives useful functions and relations used in our perturbative analysis, and in appendix \ref{app2} full detailed calculations of the potential energy are included.


\section{Setup Backgrounds}\label{sec2}

In holographic models aiming to describe QCD-like theories, the choice of the background spacetime is crucial for capturing essential features in such theories. The analytical model discussed in this paper is based on the phenomenological approach to the quark-antiquark potential proposed in \cite{Andreev_2006,Andreev_2007}. The field theory model is dual to a modified or warped AdS background, which asymptotically approaches AdS spacetime but differs from it in the IR. The warp factor is designed to capture the non-conformal aspects of QCD, enabling a more accurate description of its dynamics. The presence of this warp factor is crucial for achieving the asymptotic linearity of Regge trajectories and the linear behaviour of the interquark potential \cite{Karch_2006}. On the field theory side, this non-conformal coefficient is interpreted as the mass gap of the QCD theory for a heavy probe meson. In order to study the effect of the field theory deformation on the interquark potential, we consider such gravitational backgrounds in the absence or presence of the horizon, which are dual to QCD-like models at zero and finite temperature, respectively.

The first bulk gravity theory that we would like to consider is the Modified AdS (MAdS) Euclidean metric, which is dual to a zero-temperature QCD-like model \cite{Andreev_2006},
\begin{equation}\label{MAdS}
	ds^2=\left(\frac{R}{z}\right)^2\,h(z)\left(dt^2+d\vec{x}^2+dz^2\right), \qquad
	h(z)=e^{c z^2/2}~,
\end{equation}
where $R$ is the asymptotic $AdS_5$ radius, $z$ is radial coordinate, and $\vec{x}\equiv (x_1,x_2,x_3)$. The boundary is located at $z
\rightarrow 0$ and the function $h(z)$, which appears as the metric warp factor, introduces non-conformality to the dual theory. The conformal results are recovered in the limit of $c\rightarrow 0$. As mentioned in the introduction, adding $T\bar{T}$ deformation to the dual theory locates the boundary at some finite cutoff $z_c$, where the deformed QCD-like theory lives. 

The other background is dual to a QCD-like theory at finite temperature, where its Euclidean form is
\begin{equation}\label{MBH}
	ds^2=\left(\frac{R}{z}\right)^2\,h(z)\left(f(z)dt^2+d\vec{x}^2+\frac{dz^2}{f(z)} \right),\qquad f(z)=1-\left(\frac{z}{z_H}\right)^4~,
\end{equation}  
where $f(z)$ is the blackening factor and $z_H$ is the location of horizon. The temperature associated with this background is $T=1/\pi z_H$. This bulk background with a warp factor is named the Modified Black Hole background (MBH).

 The backgrounds used in this paper, the MAdS Euclidean metric \eqref{MAdS} and the finite-temperature metric \eqref{MBH}, are among the initial AdS/QCD models constructed to phenomenologically reproduce quark confinement and the interquark potential in the dual boundary field theory. These types of warped AdS spacetimes can generally be understood as solutions to an action that couples gravity to a scalar field, often identified as a dilaton, $\phi$. For a brief review of such backgrounds, see \cite{ballonbayona2024}. The profile of the dilaton differs in different phenomenological models, and in the backgrounds discussed here is assumed to be constant \cite{Andreev_2006,Andreev_2007}. Writing the energy-momentum tensor based on Einstein-dilaton gravity shows that the scalar field acts as an effective cosmological constant and the spacetime must have a constant curvature. However, the metrics employed in this study, equations \eqref{MAdS} and \eqref{MBH}, feature a non-trivial warp factor $h(z) = e^{c z^2/2}$ which varies with the radial coordinate $z$ (for $c \neq 0$). Consequently, such spacetimes do not possess constant curvature. Therefore, for these specific warped metrics to be consistent solutions to the full Einstein-scalar field equations, the scalar field $\phi$ cannot be strictly constant throughout the bulk. This highlights that the assumption of a constant scalar field within these models is primarily a phenomenological simplification. While it allows for a tractable analysis and effectively reproduces key features like confinement observed in the QCD-like theories, it implies that the full underlying microscopic theory includes a dynamically evolving scalar field that dictates the precise form of the spacetime warp factor.

Generally speaking, it is important to note that the specific form of the modified metric may vary depending on the details of the QCD-like theory under consideration. Different models employ various additional ingredients, deformations, or background fields to capture different aspects of QCD. The choice of the modified metric is guided by the desired properties and phenomena to be explored within the holographic dual framework.

To explore the QCD features encoded in these bulk holographic backgrounds, one can compute the interquark potential, as we will discuss in more detail in the following sections. In the dual field theory, obtaining a real value for the distance between a quark-antiquark pair imposes an upper bound on the radial coordinate. In our convention, this bound is denoted by $z_0$ and is given by $z_0=\sqrt{2/c}=\sqrt{2}/\Lambda_0 $~\cite{Andreev_2006}, where $\Lambda_0$ is the energy scale associated with $z_0$. This scale corresponds to the mass of the lightest glueball state that plays the role of a meson state in the QCD-like theory \cite{Polchinski_2002}. Moreover, $z_0$ marks the point where the effective string tension reaches its minimum. Therefore, these confining backgrounds exhibit a radial horizon, determined by the conformal factor $c$. In the limit $c\rightarrow 0$, we recover the unbounded radial extent of the pure AdS background or, at finite temperature, the radial domain bounded by the black hole horizon. 

It has also been shown that $z_0$ determines the critical temperature at which the field theory undergoes a phase transition from confinement to deconfinement \cite{Andreev_2007}
\begin{equation}
	T=T_c|_{z_H\rightarrow z_0}=\frac{1}{\pi z_H}=\frac{1}{\pi}\sqrt{\frac{c}{2}}=\frac{1}{\pi}\frac{\Lambda_0}{\sqrt{2}}~.
\end{equation} 
We will elaborate more on these points in the following sections. 

In this paper, we study the effect of  $T\bar{T}$ deformation on the interquark potential, which corresponds to introducing a finite UV cutoff in these backgrounds. Additionally, we examine the critical transition point mentioned above to study any qualitative changes in the leading behaviour of meson potential energy.  To this end, in the next section, we briefly summarize the $T\bar{T}$ deformation and the flow it induces on the field theory side. We then show whether such a deformation can be applied to our gravitational metrics, which are dual to a boundary QCD-like theory at zero or finite temperature. 

\section{Generalization of The $T\bar{T}$ Deformation to QCD-like Theories}\label{sec3}

The purpose of this section is to establish a consistent framework for studying the $T\bar{T}$ deformation in holographic QCD-like theories. Since the original formulation of the $T\bar{T}$ deformation is intrinsically two-dimensional and rooted in conformal field theory \cite{zamolodchikov:2004expectation, smirnov:2017space, Cavaglia:2016oda}, we begin by briefly reviewing its defining properties in two dimensions.  We then discuss how these ideas can be extended to higher-dimensional theories within a holographic setting. Finally, we describe how this deformation is implemented in holographic QCD models. 

In two-dimensional quantum field theories, the $T\bar{T}$ deformation is defined through a specific composite operator constructed from the energy-momentum tensor components,
\begin{equation}
	T\bar{T} = -\pi^2 det\;T_{\mu\nu} = 4\pi^2 \left( T_{zz}T_{\bar{z}\bar{z}}- T_{z\bar{z}}^2\right) ,
\end{equation}
where $(z,\bar{z})$ are the holomorphic and anti-holomorphic coordinates, and the coefficient $4\pi^2$ is related to specific conventions \cite{zamolodchikov:2004expectation,smirnov:2017space,Cavaglia:2016oda}. A remarkable feature of this construction is that it generates an exact and closed renormalization group flow, despite the fact that the operator is irrelevant. The deformation is implemented by the flow equation,
\begin{equation}
	\frac{\partial S_\lambda}{\partial \lambda} = \int d^2x\,\sqrt{g}\, T\bar{T}(x) ,
\end{equation}
where $g$ denotes the determinant of the field theory metric and $\lambda$ is the coupling of the deformation. The $T\bar{T}$ operator has mass dimension four. Therefore, for the action to be Lorentz invariant, the coupling $\lambda$ must have mass dimension  $\Delta_{\lambda} = -2$. Hence, from the RG perspective, this is an irrelevant deformation. On the other hand, in a theory with a single dimensionful parameter $\lambda$, Weyl rescaling implies that the variation of the effective action $S$ with respect to $\lambda$ takes the form 
\begin{equation}
	\lambda \frac{\partial S}{\partial \lambda} = \frac{1}{\Delta_{\lambda}}\int d^2x\,\sqrt{g}\, T^\mu_{\ \mu}(x) .
\end{equation}
By comparing the two variations above, one obtains a non-vanishing result for the trace of the energy-momentum tensor even in conformal field theories,
\begin{equation}
	T^\mu_{\ \mu} = \Delta_{\lambda} \lambda\,\,T\bar{T} .
\end{equation}
This result plays a central role in determining the spectrum and thermodynamics of the deformed theory \cite{smirnov:2017space,zamolodchikov:2004expectation}. The relation is purely field-theoretic and relies crucially on special factorization properties that hold only in two dimensions \cite{zamolodchikov:2004expectation}.

Motivated by these results, the concept of the $T\bar{T}$ deformation has been extended to higher-dimensional quantum field theories within the holographic framework \cite{Hartman:2018tkw, Taylor:2018xcy}. In dimensions $d>2$, however, the determinant structure underlying the two-dimensional $T\bar{T}$ operator is no longer unique. Therefore, a natural generalization for the deformation has been proposed in the form of a quadratic invariant constructed from the energy-momentum tensor, 
\begin{equation}\label{deformation_operator}
	X_d = T_{\mu\nu}T^{\mu\nu} - \frac{1}{d-1}(T^\mu_{\ \mu})^2 ,
\end{equation}
which posses the appropriate scaling dimension in arbitrary spacetime dimension $d$ and reduces to the original $T\bar{T}$ operator when $d=2$ \cite{Hartman:2018tkw,Taylor:2018xcy}. The corresponding trace equation takes the following form:
\begin{equation}\label{general_floweq}
	T^\mu_{\ \mu} = -d\, \lambda \left(T_{\mu\nu}T^{\mu\nu}-\frac{1}{d-1}(T^\mu_{\ \mu})^2\right) ,
\end{equation}
where the deformation parameter $\lambda$ has scaling dimension $\Delta_{\lambda}=-d$. However, unlike in two dimensions, the resulting flow equation is no longer guaranteed to be exactly solvable. The higher-dimensional generalization of the $T\bar{T}$ deformation was originally motivated by the idea that introducing a finite radial cutoff in the bulk gravity theory corresponds to deforming the dual boundary theory by irrelevant operators. This idea was examined in the two-dimensional CFT dual to the BTZ black-hole geometry \cite{McGough2018}. Within this framework, the expectation value of the stress-energy tensor in the deformed theory is identified with the renormalized Brown-York stress tensor evaluated on the cutoff surface $z=z_c$, where $z$ is the radial coordinate in the gravitational background  \cite{Hartman:2018tkw, Taylor:2018xcy}. Consequently, the trace relation \eqref{general_floweq} is not imposed \emph{a priori}; rather, it emerges from the gravitational constraints of the bulk theory. In particular, the Hamiltonian constraint of Einstein gravity relates the trace of the stress tensor evaluated on the cutoff surface to a specific quadratic combination of its components, which reproduces \eqref{general_floweq} upon identifying
%
\begin{equation}\label{lambda}
	{\lambda} = \frac{\kappa^2}{2d R^{d-1}}z^d_c~,
\end{equation}
where $\kappa^2=8\pi G_N^{(d+1)}$ and $R$ is the AdS radius. Therefore, from the holographic perspective, the deformation parameter $\lambda$ is not an arbitrary coupling but is instead tied to the location of the radial cutoff surface \cite{McGough2018, Hartman:2018tkw}. This correspondence provides a geometric interpretation of the higher-dimensional deformation operator and clarifies the central role played by the trace of the energy-momentum tensor. Details of this derivation are provided in different references such as \cite{Ebrahim:2023ush}.

While this picture has been extensively explored in the context of conformal or nearly conformal field theories with asymptotically AdS duals, its extension to QCD-like theories remains far less clear. Such theories are intrinsically non-conformal and possess a non-vanishing trace anomaly even in the absence of irrelevant deformations. As a result, the trace of the energy-momentum tensor in these theories receives contributions not only from irrelevant deformations but also from the intrinsic breaking of scale invariance associated with confinement. This raises several questions. In particular, it is not \emph{a priori} obvious whether the holographically defined energy-momentum tensor remains finite and well-defined in confining backgrounds, nor whether the generalized $T\bar{T}$ operator constructed from it exhibits regular behaviour near the UV boundary. Furthermore, it is crucial to understand whether the equation relating the trace of the stress tensor to the quadratic invariant continues to provide a meaningful definition of the deformation parameter in the presence of confinement and thermal effects at finite temperature. In the following subsections, we address these issues by explicitly constructing the holographic energy-momentum tensor in a modified AdS background. We then investigate the associated generalized $T\bar{T}$ operator and analyze its behaviour both at zero and finite temperature. Through a systematic near-boundary expansion, we examine the finiteness and consistency of the deformation and determine whether a well-defined perturbative deformation parameter can be identified. This analysis establishes the foundation for the explicit calculations presented in the following subsections.

\subsection{$T\bar{T}$ Deformation in the Modified-AdS Background}\label{subsec3-1}

We first consider the five-dimensional modified Euclidean AdS geometry \eqref{MAdS}. To extract the energy-momentum tensor of the dual field theory, we follow the standard holographic prescription, which employs the Brown-York stress tensor together with appropriate counterterms \cite{Balasubramanian:1999re, Brown:1992br,de_Haro_2001}. According to this prescription, the renormalized holographic energy-momentum tensor $\tilde{T}_{\mu\nu}^{ren.}$, where tilde denotes a quantity computed using the bulk gravity metric, is obtained from the Euclidean bulk action supplemented by the Gibbons-Hawking-York boundary term and the standard counterterm proportional to the determinant of the induced metric,
\begin{equation}
	S_{bulk}=-\frac{1}{16\pi G_N^{(5)}}\int d^5x \sqrt{g}~(R-2\Lambda)-\frac{1}{8\pi G_N^{(5)}} \int d^4x \sqrt{\gamma} ~K + \frac{1}{8\pi G_N^{(5)}} \int d^4x \sqrt{\gamma} ~\frac{d-1}{R}~,
\end{equation}
where $\gamma_{\mu\nu}$ is the induced metric on the cutoff. The holographic energy-momentum tensor is obtained by varying the bulk action with respect to  $\gamma_{\mu\nu}$ as ${\tilde{T}}^{ren}_{\mu\nu}=\frac{-2}{\sqrt{\gamma}} \frac{\delta S_{bulk}}{\delta \gamma^{\mu\nu}}$, which becomes
\begin{equation}\label{BY-tensor}
	\tilde{T}_{\mu\nu}^{ren.} = \tilde{T}_{\mu\nu}^{BY} + \tilde{T}_{\mu\nu}^{CT} = \frac{1}{8\pi G_N^{(5)}}\left(K_{\mu\nu}-K\gamma_{\mu\nu}+\frac{d-1}{R}\gamma_{\mu\nu}\right)~,
\end{equation}
where $BY$ denotes the Brown-York stress tensor. We also have $K=\gamma^{\mu\nu} K_{\mu\nu}$, where $K_{\mu\nu}$ is the extrinsic curvature on the cutoff surface. The signs are chosen according to the sign convention used here. To go further and calculate the quasi-local stress tensor, we must first obtain the coordinate transformation where the metric takes the Fefferman-Graham (FG) form as \cite{de_Haro_2001}
\begin{equation}
	ds^2 = \frac{R^2}{\rho^2} \left(d\rho^2 + g_{\mu\nu}(\rho,x) dx^\mu dx^\nu\right), \qquad \text{with} \qquad 	g_{\mu\nu}(\rho,x) = g_{\mu\nu}^{(0)}+\rho^2 g_{\mu\nu}^{(2)}+\rho^4 g_{\mu\nu}^{(4)}+\cdots .
\end{equation}
Comparing the warped metric \eqref{MAdS} with the FG form, we use the asymptotic expansion of the metric to derive the following coordinate transformation as $\rho$ or $z$ approaches zero,
%
%
\begin{equation}
	z = \rho - \frac{1}{8}c\rho^3 + \frac{1}{32}c^2\rho^5 -\frac{11 }{1152}c^3 \rho^7+\frac{79}{24576} c^4 \rho^9+\mathcal{O}(\rho^{11}),
\end{equation}
which ensures $g_{\rho\rho}=R^2/\rho^2$. Terms up to ninth order in $\rho$ have been kept so that our final result is accurate up to fourth order in $\rho$. Substituting this into the metric \eqref{MAdS} and expanding up to $\rho^4$, as our boundary dimension is four, we obtain
\begin{equation}\label{cutoffmetric}
	g_{\mu\nu}(\rho,x)=\delta_{\mu\nu} \left(1+\frac{3}{4}c\rho^2+\frac{7}{64}c^2\rho^4-\frac{1}{144}c^3\rho^6+\frac{1}{1024}c^4\rho^8+ \mathcal{O}(\rho^{10})\right).
\end{equation}
%
$g_{\mu\nu}(\rho_c,x)$ gives the metric of the QCD-like theory living on the cutoff. Thus, the intrinsic curvature at the cutoff is zero, and the AdS counterterm we have used is sufficient. Our next step is to calculate the holographic stress tensor on the cutoff hypersurface at fixed radial cutoff $\rho_c$.  The extrinsic curvature tensor on the cutoff hypersurface reads,
\begin{equation}\label{extrinsic_curv}
	K_{\mu\nu}=\frac{1}{2}\mathcal{L}_n \gamma_{\mu\nu}=\frac{1}{2}n^\rho \partial_\rho \gamma_{\mu\nu},
\end{equation}
where $\mathcal{L}_n$ is the Lie derivative of the induced metric, $\gamma_{\mu\nu}=\frac{R^2}{\rho^2} g_{\mu\nu}$, on the cutoff surface \cite{Carroll:2004st}. Note that we work with the sign convention where the outward-pointing unit normal vector to this cutoff slice, $n^{\rho}$, is defined with the minus sign, $n^\rho=-\rho/R$. Using the explicit form of the metric gives the extrinsic curvature on the cutoff as
\begin{equation}
	K_{\mu\nu}=R\left(\frac{1}{\rho_c^2}-\frac{7}{64}c^2 \rho_c^2+\frac{1}{72}c^3\rho_c^4-\frac{3}{1024}c^4\rho_c^6+\mathcal{O}(\rho_c^8)\right)\delta_{\mu\nu}.
\end{equation}
%
Therefore, we arrive at a remarkably simple form for the renormalized bulk quasi-local stress tensor in FG gauge,
\begin{equation}\label{Zerotensor}
	\tilde{T}_{\mu\nu}^{ren.}=\frac{R}{8\pi G_N^{(5)}}\left(\frac{9}{4}c+\frac{21}{32}c^2 \rho_c^2-\frac{1}{16} c^3\rho_c^4+\frac{3}{256} c^4\rho_c^6+\mathcal{O}(\rho_c^8) \right)\delta_{\mu\nu}~.		
\end{equation}
The stress tensor is nonzero because of the non-conformal parameter $c$. As mentioned earlier, $c$ can be considered proportional to the mass gap in the holographic QCD theory, as $\Lambda_0^2$. Therefore, the finite constant contribution in the stress tensor may indicate the shift in the vacuum energy density due to confinement. Since vacuum energy is scheme-dependent, we define the physical stress tensor by subtracting this constant shift, which gives
\begin{equation}
	\tilde{T}_{\mu\nu}^{phys} = \tilde{T}_{\mu\nu}^{ren.}-\tilde{T}_{\mu\nu}^{vac.}~~~~ where ~~~~ \tilde{T}_{\mu\nu}^{vac.}=\frac{R}{8\pi G_N^{(5)}}\frac{9}{4}c~.
\end{equation}
In fact, in holographic renormalization, local divergences in the boundary stress tensor, in the limit $\rho_c\rightarrow 0$, include contributions that can be interpreted as a scheme-dependent vacuum energy. Such contributions, which are proportional to the boundary metric, can be absorbed by adding covariant local counterterms or, as we did, by background subtraction relative to a reference vacuum (in our case, Modified AdS). The remaining finite part of the stress tensor then encodes the physical energy–momentum tensor of the deformed theory. This procedure and its scheme dependence have been discussed in detail in the holographic renormalization framework \cite{de_Haro_2001}.

So far we have obtained the holographic quasi-local stress tensor. To compute the effective field theory energy-momentum tensor, we use the fact that under a boundary Weyl transformation, the relationship is given by $T_{\mu\nu}=\left(\frac{R}{\rho_c}\right)^{d-2}\tilde{T}^{ren}_{\mu\nu}$ \cite{Hartman:2018tkw}. Thus, for the metric on the cutoff $g_{\mu\nu}(\rho_c,x)$ in \eqref{cutoffmetric} the stress tensor of the dual effective field theory becomes
\begin{equation}
\label{EFTT}
	\langle T_{\mu\nu} \rangle	=\frac{R^2}{\rho_c^2}
	\tilde{T}_{\mu\nu}^{phys}=\frac{R^3}{8\pi G_N^{(5)}}\left(\frac{21}{32}c^2-\frac{1}{16} c^3\rho_c^2+\frac{3}{256} c^4\rho_c^4+\mathcal{O}(\rho_c^6)\right)\delta_{\mu\nu},
\end{equation}
which is proportional to the non-conformal parameter $c^2$ and becomes zero for a conformal system, as we expect. Furthermore, it is conserved, as indicated by the condition $\partial_{\mu}T^{\mu\nu}=0$, since it does not depend on the boundary coordinates. This result confirms the consistency of the holographic renormalization calculations performed in modified AdS backgrounds. For comparison with the results in the following subsection, we also give the relation for the trace of the stress tensor of the effective field theory living on the cutoff
\begin{equation}
\label{traceT0}
	\langle T_{\mu}^{\mu}\rangle = \frac{R^3}{8\pi G_N^{(5)}}\left(\frac{21}{8}c^2-\frac{71}{32}c^3\rho_c^2+\frac{729}{512}c^4\rho_c^4+\mathcal{O}(\rho_c^6)\right)
\end{equation}	
Having derived the effective field theory energy-momentum tensor \eqref{EFTT}, we can evaluate the deformation operator of the field theory, $X_4$. Inserting \eqref{EFTT} into the equation \eqref{deformation_operator} for the deformation operator leads to the desired irrelevant deformation for the boundary QCD-like theory,
\begin{equation}
\label{def}
X_{4} = T_{\mu\nu} T^{\mu\nu}-\frac{1}{3}	\langle T_{\mu}^{\mu}\rangle^2
	=\frac{R^6}{(8\pi {G_N^{(5)}})^2} \left(-\frac{147}{256}c^4+\frac{497}{512}c^5\rho_c^2-\frac{25391}{24576}c^6\rho_c^4+\mathcal{O}(\rho_c^6)\right),
\end{equation}
where one should note that the indices in the above equation are raised or lowered using the metric on the cutoff $g_{\mu\nu}(\rho_c,x)$ in \eqref{cutoffmetric}. It is easy to see that this operator is regular near the UV boundary where $\rho_c\rightarrow 0$ as we expect.

Before concluding this subsection, we should recall that the soft-wall metric \cite{Andreev_2006, Andreev_2007} used in this work should be regarded as a phenomenological background encoding infrared confinement effects rather than a complete solution of five-dimensional Einstein–dilaton gravity. This metric comes from a bottom-up approach to AdS/QCD.  While the geometry does not satisfy the classical Einstein equations with a canonical scalar source, it remains asymptotically AdS and therefore preserves the ultraviolet structure required for holographic renormalization. Since UV divergences are determined solely by near-boundary data, the standard counterterm prescription remains valid. The deviation from Einstein dynamics can be interpreted as the presence of an effective bulk matter sector whose detailed form is not specified within the bottom-up construction. In the dual field theory, this corresponds to turning on a deformation and moving away from a fixed point. Thus, the geometry can be viewed as the gravitational dual of a deformed QFT state. This approach is standard in AdS/QCD models and is sufficient for extracting physically meaningful boundary observables \cite{Rougemont_2024,ballonbayona2024}.

In the next subsection, we will repeat these calculations for the Euclidean thermal background \eqref{MBH}.


  \subsection{$T\bar{T}$ Deformation in the Modified-Black Hole Background}\label{subsec3-2}

 We now turn our attention to the finite-temperature case, where the gravity geometry is given in \eqref{MBH}, described by the thermal Euclidean geometry in the presence of an exponential warp factor.  In the presence of the $T\bar{T}$ deformation, we introduce the UV boundary to be located at $z = z_c$. Following the previous section's prescription, we try to write this metric in Fefferman-Graham form, which leads to the following coordinate redefinition in the limit $(\rho \to 0)$,

\begin{equation}
	z = \rho - \frac{c}{8} \rho^3 + \frac{1}{8}\left(\frac{c^2}{4}-\frac{1}{z_H^4}\right) \rho^5+ \frac{c}{192}\left(-\frac{11 c^2}{6}+\frac{17}{z_H^4}\right) \rho^7+ \frac{1}{128}\left(\frac{79 c^4}{192}-\frac{25 c^2}{4 z_H^4}+\frac{3}{z_H^8}\right) \rho^9+ \mathcal{O}(\rho^{11}).
\end{equation}
Again, we have kept terms up to ninth order in $\rho$ to have an accurate stress tensor up to fourth order in $\rho$. Therefore, the final form of the thermal metric in the FG coordinate reads as
%
\begin{equation}
	\begin{aligned}
		g_{tt}(\rho) &= 1+\frac{3}{4}c\rho^2 +\left(\frac{7 c^2}{64}-\frac{3}{4z_H^4}\right)\rho^4 - \left(\frac{c^3}{144}+\frac{c}{3z_H^4}\right)\rho^6 +\left(\frac{c^4}{1024}+\frac{3 c^2}{64 z_H^4}+\frac{1}{4 z_H^4}\right)\rho^8 +\mathcal{O}(\rho^{10}),\\
		g_{ij}(\rho) &= \left(1+\frac{3}{4}c\rho^2 +\left(\frac{7 c^2}{64}+\frac{1}{4z_H^4}\right)\rho^4-\left(\frac{c^3}{144}+\frac{c}{12 z_H^4}\right)\rho^6 +\frac{c^4}{1024} \rho^8+\mathcal{O}(\rho^{10})\right)\delta_{ij}~,
	\end{aligned}\label{cutoffmetrict}
\end{equation}
where $i$ and $j$ run over the boundary spatial coordinates 1 to 3. Following the steps mentioned in the previous subsection, we continue the analysis by extracting the extrinsic curvature at the cutoff surface $\rho=\rho_c$ imposed by $T\bar{T}$ deformation. Using the same convention to define the outward-pointing unit normal vector $n^{\rho}$ and substituting it into the equation \eqref{extrinsic_curv}, the extrinsic curvature components on the cutoff read
\begin{equation}
	\begin{aligned}
		K_{tt} & = R \left(\frac{1}{\rho_c^2} - \left(\frac{7 c^2}{64} - \frac{3}{4 z_H^4}\right)\rho_c^2 + \left(\frac{c^3}{72} + \frac{2 c}{3 z_H^4}\right)\rho_c^4 - \left(\frac{3 c^4}{1024} + \frac{9 c^2}{64 z_H^4}+ \frac{3}{4 z_H^8}\right)\rho_c^6+\mathcal{O}(\rho_c^{8})\right)~,\\
		K_{ij} & = R \left(\frac{1}{\rho_c^2} - \left(\frac{7 c^2}{64} + \frac{1}{4 z_H^4}\right)\rho_c^2 + \left(\frac{c^3}{72} + \frac{c}{6 z_H^4}\right)\rho_c^4 - \frac{3 c^4}{1024}\rho_c^6+\mathcal{O}(\rho_c^{8})\right)\delta_{ij}~.
	\end{aligned}
\end{equation} 
%
%
Our goal is to obtain the energy-momentum tensor of the effective field theory living on the cutoff. Therefore, we first define the renormalized bulk quasi-local stress tensor, using \eqref{BY-tensor}. Then, similar to the previous subsection, we subtract the vacuum energy contribution and, through the Weyl rescaling transformation, $T_{\mu\nu}=\left(\frac{R}{\rho_c}\right)^{d-2}\tilde{T}^{ren}_{\mu\nu}$, the stress tensor components of the $T\bar{T}$-deformed QCD-like theory become  
%
\begin{equation}
	\begin{aligned}       
		&\langle T_{tt} \rangle =\frac{R^3}{8 \pi G_N^{(5)}}\left(\frac{21 c^2}{32} + \frac{3}{2z_H^4} -\left(\frac{c^3}{16} + \frac{3 c}{z_H^4}\right) \rho_c^2+\left(\frac{3c^4}{256} + \frac{15 c^2}{32 z_H^4}-\frac{3}{2 z_H^8}\right) \rho_c^4+\mathcal{O}(\rho_c^6)\right),\\     
		&\langle T_{ij} \rangle =\frac{R^3}{8 \pi G_N^{(5)}}\left(\frac{21 c^2}{32} - \frac{1}{2z_H^4} -\left(\frac{c^3}{16} + \frac{3 c}{4 z_H^4}\right) \rho_c^2+\left(\frac{3c^4}{256} + \frac{c^2}{32 z_H^4}-\frac{1}{2 z_H^8}\right) \rho_c^4+\mathcal{O}(\rho_c^6)\right)\delta_{ij}.
	\end{aligned}
\end{equation}
These expansions confirm that the $T\bar{T}$ deformation is finite, well-defined, and applicable to confining theories with finite temperature. The radial cutoff $\rho_c$ acts as a physical UV scale controlling both the irrelevant deformation and the emergence of energy scales in the dual theory. Also, we can easily see that the stress tensor is conserved, as it is proportional to $\delta_{ij}$. Raising the indices using the metric of the effective field theory which lives on the cutoff, $g_{\mu\nu}(\rho_c,x)$ in \eqref{cutoffmetrict}, and is flat, the trace of the stress tensor reads as
\begin{equation}
\label{tracet}
		\langle T^\mu_{\mu}\rangle =  \frac{R^3}{8 \pi G_N^{(5)}}\left(\frac{21 c^2}{8}-\left(\frac{71 c^3}{32} + \frac{21 c}{4 z_H^4}\right) \rho_c^2+\left(\frac{729 c^4}{512} + \frac{9 c^2}{2 z_H^4}-\frac{3}{2 z_H^8}\right) \rho_c^4+\mathcal{O}(\rho_c^6)\right)~.
\end{equation}
Therefore, the trace of the effective field theory stress tensor remains finite in the limit $\rho_c \rightarrow 0$ and is proportional to the non-conformal factor, $c$. It encodes the breaking of conformal invariance, and in holographic QCD-like theories, it corresponds to the emergence of a nonzero gluon condensate.  
Now that we have the components of the physical energy-momentum tensor for the boundary-deformed QCD-like theory, we can obtain the irrelevant deformation operator in the boundary theory, which becomes  
\begin{equation}
\label{X4T}
	X_{4}= \frac{R^6}{(8\pi {G_N^{(5)}})^2} \left(-\frac{147}{256}c^4+\frac{3}{z_H^8}+\left(\frac{497 c^5}{512}+\frac{147 c^3}{64 z_H^4}-\frac{45 c}{4 z_H^8}\right)\rho_c^2-\left(\frac{25391 c^6}{24576}+\frac{1001 c^4}{256 z_H^4}-\frac{639 c^2}{32 z_H^8}\right)\rho_c^4-+\mathcal{O}(\rho_c^6)\right)
\end{equation}
This result is similar to the result we obtained in the previous section \eqref{def}, except for the term which depends on the horizon and is due to the thermal effects. It reduces to \eqref{def} where $z_h\rightarrow \infty$. 

If we had not removed the vacuum contribution to the renormalized tensor, then we would have divergences in the leading $\rho_c^{-4}$ and subleading $\rho_c^{-2}$ orders in the limit where $\rho_c$ goes to zero. These divergences are expected due to the constant scalar field and warp factor in the phenomenological background. In the full theory with the scalar field configuration that produces the warp factor in the bulk metric, these divergences will be cancelled by the appropriate counterterms.  

To conclude this section, we examine the validity of the deformation dictionary \eqref{general_floweq}. A closer look at the terms appearing in the deformation operator reveals that the leading contributions have two distinct origins: the first term, which is proportional to $\frac{-147}{256}c^4$, arises solely from the non-conformal nature of the undeformed theory, while the second, which is proportional to $\frac{3}{z_H^8}$, originates exclusively from the thermal effects and is a temperature-dependent contribution. The remaining terms appear at higher orders in $\rho_c$ and encode the interplay between the deformation, which is governed by the radial cutoff in the UV, and the thermal and non-conformal effects in the IR. 

As mentioned above, the non-conformal contributions originate from the matter sector of the full theory. However, due to the phenomenological nature of the background, the details of the corresponding scalar-field configuration are not available here, and we can not fully disentangle these contributions from the deformation effects. Therefore, to check whether we can recover the deformation dictionary, we focus on comparing the terms in the deformation operator $X_4$, given in \eqref{X4T}, with those in the trace of the effective field theory stress tensor, given in \eqref{tracet}, that remain in the conformal limit $c\rightarrow 0$. The surviving contribution in $X_4$ is the leading-order term $\frac{R^6}{(8\pi {G_N^{(5)}})^2} \frac{3}{z_H^8}$, whereas the corresponding term in the trace relation is  $-\frac{R^3}{8 \pi G_N^{(5)}}\frac{3}{2 z_H^8}\rho_c^4$. Comparing these contributions and imposing the deformation relation \eqref{general_floweq}, we obtain ${\lambda} = \frac{\kappa^2}{8 R^{3}}\rho^4_c$, in agreement with the expected expression in \eqref{lambda}. This agreement provides a nontrivial consistency check of the deformation operator we have obtained, even in the absence of a complete specification of the bulk background. In contrast, such a check was not possible in the last subsection, where all the contributions were proportional to the non-conformal parameter, making it impossible to disentangle the effects of the non-conformal dynamics from those of the deformation. 

Having established the applicability of this deformation framework to QCD-like theories, we now turn to its physical implications. In the following section, we investigate how the $T\bar{T}$ deformation modifies the quark-antiquark potential energy. 

\section{Wilson Loop and Potential Energy}\label{sec4}

The potential energy between a quark and antiquark pair can be probed through the temporal Wilson Loop (WL), a gauge-invariant operator that characterizes the non-local dynamics of the quark-antiquark pair\cite{casalderrey2014gauge,Maldacena_1998,Brandhuber1998}. The expectation value of the Wilson loop operator provides crucial insights into the interquark potential, such as confinement of quarks at large distances and the formation of mesons as bound states. To understand the connection between the Wilson loop and the potential energy of a quark-antiquark pair, let us consider a path-ordered exponential of the gauge potential. For a quark-antiquark pair located at spacetime points $x$ and $y$, respectively, the Wilson loop is defined as follows,
\begin{equation}
	W(\mathcal{C})=Tr\left(\mathcal{P} e^{i\oint_\mathcal{C}A_\mu~dx_\mu}\right),
\end{equation}
where $\mathcal{C}$ denotes a closed loop in spacetime, connecting the points $x$ and $y$. Also, $A_\mu$ represents the gauge potential, and $\mathcal{P}$ stands for path ordering. The Wilson loop operator quantifies the phase acquired by a quark moving along a closed path due to its interaction with the gauge field.
In QCD, the expectation value of the Wilson loop can be related to the potential energy of a quark-antiquark pair. In the case of a static quark-antiquark pair separated by a distance $l$ in Euclidean signature, the potential energy can be extracted from the large-distance $(\tau\rightarrow \infty)$ behaviour of the Wilson loop:
\begin{equation}
	\left<W(\mathcal{C})\right>= e^{-\tau E_{tot}(l)}, \qquad E_{tot}(l)=2m+V(l)
\end{equation}
where $\tau$ is the temporal extent of the loop, and $\mathcal{C}$ is chosen to be a rectangle with sides of length $\tau$ and $l$ \cite{casalderrey2014gauge}. $E_{tot}(l)$ is the total energy of the meson state that we consider. Also, $2m$ is the quark-antiquark rest mass, and $V(l)$ is the potential energy between the quark and antiquark as a function of their separation distance.
In the holographic framework of the AdS/QCD correspondence, the Wilson loop finds a natural counterpart in the dual gravitational description. This remarkable correspondence allows for the extraction of the potential energy between a heavy (non-dynamical) quark-antiquark pair. Specifically, the expectation value of the Wilson loop in the QCD-like theory can be related to the minimal area of a string worldsheet in the higher-dimensional gravitational background \cite{Maldacena_1998}. In the large-$N_c$ limit and for a strongly coupled gauge theory, the string partition function $Z_{string}[\mathcal{C}]$ simplifies and can be written as the exponential of the classical Nambu-Goto string action $S_{NG}(\mathcal{C})$ in Euclidean signature as follows,
\begin{equation}
	\left<W(\mathcal{C})\right>=e^{-S_{NG}(\mathcal{C})}~.
\end{equation}
So to obtain the potential energy, we just need to find and calculate qualitatively the classical string action, which is defined as below,
\begin{equation}\label{Nambu-Goto}
	S_{NG}=\frac{1}{2\pi \alpha^\prime}\int~d\tau~d\sigma~\sqrt{det(g_{ab})}~,
\end{equation}
where $\alpha^\prime=l_s^2$ and $l_s$ is the string length. $g_{ab}$ is the induced metric on the string worldsheet. The worldsheet parametrization in the static gauge is given by  $(\tau,\sigma)=(t,x)$.

The expectation value of the Wilson loop is sensitive to the underlying dynamics of the theory. In the context of QCD, the potential energy extracted from the Wilson loop exhibits confinement behaviour at large distances, indicating that the energy required to separate the quark-antiquark pair grows linearly with their separation. This linear confinement potential is a hallmark of QCD and is responsible for the confinement of quarks and gluons within color-neutral hadrons \cite{casalderrey2014gauge}. The general behaviour of the potential energy can be written in the following form,
\begin{align}
	V(l)=
	\left\{
	\begin{alignedat}{2}
		& p\left(-\frac{\kappa_0}{l}+\sigma_0 l+\mathcal{O}(l^3)\right)
		& \qquad & l \to 0, \\[4pt]
		& p (\sigma l)
		& \qquad & l \to \infty ,
	\end{alignedat}
	\right.
\end{align}
where $p\simeq 0.94$, $\kappa_0\simeq 0.23$, and $\sigma_0\simeq0.16~GeV^2$ is the string tension and $\sigma\simeq 0.19~GeV^2$ is the effective string tension for $c=0.9~GeV^2$ \cite{Andreev_2006}. This potential has the expected $1/l$ and linear behaviour at short and large distances, respectively. In fact, the heavy-quark potential is an observable in QCD theory which does not involve the dynamics of the quark and antiquark pair, so it is a perfect probe for the confinement phenomenon \cite{Andreev_2006}. In the following sections, we investigate how this potential is modified by introducing the irrelevant $T{\bar{T}}$ deformation in the field theory. 

%

\subsection{Potential Energy at Zero Temperature}\label{subsec4-1}
Having explained the details of the background in section \ref{sec2} and \ref{sec3}, we are now prepared to calculate the meson potential energy at zero temperature.  As mentioned previously, we have the MAdS background \eqref{MAdS} on the gravity side, which is dual to a QCD-like theory.  To calculate the quark-antiquark potential, we consider a heavy probe meson in the field theory with a finite separation distance $l$. We assume a static configuration in which quark and antiquark pair are extended along the $x_1=x$ direction and other spatial directions are held fixed. The field theory is modified by introducing  the $T\bar{T}$ deformation which corresponds to a finite cutoff in the gravity dual.\\
\begin{figure}[ht]
	\includegraphics[scale=0.6]{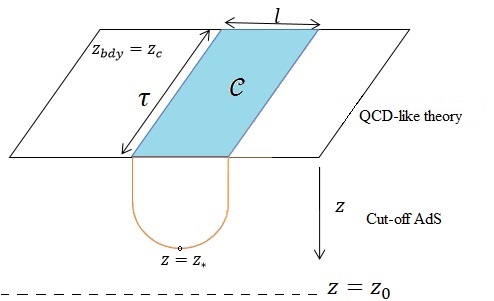}
	\caption{The blue region is a rectangular loop ($\mathcal{C}$) sitting at a finite boundary ($z_{bdy}=z_c$) where the QCD-like theory lives. The long side of the loop extends along the time direction ($\tau$), and the short side extends along the $ x_1$ direction with length $l$. The string worldsheet associated with a quark-antiquark pair is extended through the bulk space with turning point $z_*$. IR wall is located at $z=z_0$ .} 
	\label{fig:wilsonloop}
\end{figure}
The dynamic of the probe meson is holographically described by the Nambu-Goto (NG) action of a classical string with the end-points on the boundary where quark and antiquark are located. Due to the static configuration, we have considered the string profile in the bulk to be $x(z)$. Therefore the NG action reads
\begin{equation}\label{NG_zerotemp}
		S_{NG}=\frac{R^2 \tau}{\pi \alpha^\prime}\int_{z_c}^{z_*} dz~ \frac{h(z)}{z^2}~\sqrt{1+{x^\prime}^2}\;,
\end{equation}
where we have assumed the quark and antiquark are placed at $x=\frac{l}{2}$ and $x=-\frac{l}{2}$, respectively.
The integral is bounded by the cutoff surface $z_c$ and the turning point of the string world-sheet $z_*$. Since the integral does not depend on $x$ explicitly the Hamiltonian is a constant of motion. Therefore, solving the Euler-Lagrange equation with the condition, $x^\prime|_{z=z_*}=\infty$, gives
\begin{equation}\label{EOM}
  x^\prime(z)=\frac{z^2\; h(z_*)}{z_*^2\; h(z)}
  \left(1-\frac{z^4\; h^2(z_*)}{z_*^4\; h^2(z)}\right)^{-\frac{1}{2}}\;.
\end{equation}
Now, using this equation of motion, we can write the distance $ l$ between a quark and an antiquark in terms of the bulk parameters
\begin{equation}\label{general_zerotemp_L}
		l=2 z_* \int_{u_c}^{1}du~u^2 e^{\left(\frac{z_*}{z_0}\right)^2 (1-u^2)}
		\left(1-u^4 e^{2\left(\frac{z_*}{z_0}\right)^2 (1-u^2)}\right)^{-\frac{1}{2}}\;,
\end{equation}
where $u \equiv z/z_*$,  $u_c = z_c/z_*$ and we have used the explicit form of $h(z)$. It is easy to see that the integrand in the above relation is divergent as $u$ reaches 1. Expanding the integrand near $u=1$ shows that the integral is real only for $z_*<z_0$. Therefore, the meson bound state is stable only for $z_*$ bounded by $z_c$ and $z_0$. This is in fact what we expected from this background due to the warp factor in the metric \cite{Andreev_2006}. \\
This integral can be solved numerically, which we will do in the subsequent sections to check our analytic result. But to have a taste of how the quark-antiquark distance depends on the deformation parameter in the field theory, we use a systematic expansion which enables us to solve the integral analytically. The terms under the square root always have a value less than 1, and we can use a binomial expansion to expand it. This leads to
\begin{equation}\label{distance_zerotemp}
 l=2~z_* \sum_{n=0}^{\infty}\frac{\Gamma(n+\frac{1}{2})}{\sqrt{\pi}~\Gamma(n+1)}~\int_{u_c}^{1}du~u^{4n+2}~\exp{\left[(2n+1)(1-u^2)\left(\frac{z_*}{z_0}\right)^2\right]}\;.
\end{equation}
This integral can be done analytically, as we show later on. By then, we would like to obtain the potential energy between the quark and antiquark pair, similarly to $l$. As discussed previously we have $S_{NG}=\tau ~E_{q\bar{q}}=\tau ~(2m+V_{q\bar{q}})$ where $m$ is the quark rest mass. Therefore, to obtain the energy, we replace \eqref{EOM} into the NG action \eqref{NG_zerotemp} and we obtain
\begin{equation}\label{general_zerotemp_V}
	E_{q\bar{q}}=\frac{R^2}{\pi \alpha^\prime z_*}\int_{u_c}^{1} du \frac{e^{\left(\frac{z_*}{z_0}\right)^2 u^2}}{u^2}~\left(1-u^4 e^{2\left(\frac{z_*}{z_0}\right)^2 (1-u^2)}\right)^{-\frac{1}{2}}\;,
\end{equation}
where we have replaced the parameters from the bulk metric and have changed the integration variable from $z$ to $u$. Note that, similar to $l$ in \eqref{general_zerotemp_L}, the integral is real only for $z_*$ bounded by $z_0$, where the quark-antiquark pair can be stable. To get the analytical result for the energy, we do a similar expansion to $l$, and the result is
\begin{equation}\label{energy_zerotemp}
E_{q\bar{q}}=\frac{R^2}{\pi z_* \alpha^\prime} \sum_{n=0}^{\infty}\frac{\Gamma(n+\frac{1}{2})}{\sqrt{\pi}~\Gamma(n+1)}~
\int_{u_c}^{1}du~u^{4n-2}~\exp{\left[(2n+u^2(1-2n))\left(\frac{z_*}{z_0}\right)^2\right]}\;.
\end{equation}
The field theory parameters in terms of which we would like to express the energy are the temperature,  the distance between the quark and antiquark pair $l$, the energy scale $\Lambda_0$ of the QCD-like theory, which is introduced by the warp factor parameter $c$ as $\Lambda_0=c^2$, and the deformation parameter $\tilde{\lambda}$, which is defined as $\lambda^{1/d}$ and corresponds to the cutoff surface in the bulk. We introduce ${\tilde{\lambda}}$ to build a parameter of dimension length for the expansion parameters. To obtain energy in terms of these parameters, we first obtain $E$ and $l$ in terms of similar expansion parameters and then use perturbation to write $E_{q\bar{q}}$ in terms of $l$, as done in the next section.


      \subsubsection{Small Deformation and High Energy Limits}\label{subsubsec4-1-1}
To analytically determine the relation between the energy, $E_{q\bar{q}}$, and the distance $l$ of a  quark and antiquark pair in the probe meson, we solve the integrals in \eqref{distance_zerotemp} and \eqref{energy_zerotemp}, which results in incomplete gamma functions as
\begin{equation}\label{lrelation}
 	\begin{aligned}
 		l=2~z_* \sum_{n=0}^{\infty}\frac{\Gamma(n+\frac{1}{2})}{2\sqrt{\pi}~\Gamma(n+1)}&(1+2n)^{-2n-3/2}\left(\frac{z_*}{z_0}\right)^{-3-4n}~\exp{\left[(1+2n)\left(\frac{z_*}{z_0}\right)^2\right]}\\
 		&\times \left(~\Gamma\left(\frac{3}{2}+2n,u_c^2\left(\frac{z_*}{z_0}\right)^2(1+2n)\right)-\Gamma\left(\frac{3}{2}+2n,\left(\frac{z_*}{z_0}\right)^2(1+2n)\right)~\right)\;.
 	\end{aligned}
 \end{equation}
We elaborate more on incomplete gamma functions in the appendix \ref{app1}. A similar expression is obtained for the energy, which we refer the reader to appendix \ref{app2} for the detailed relation. The gamma functions are expressed in terms of the dimensionless ratios $\frac{z_*}{z_0}$ and $\frac{z_*}{z_0} u_c=\frac{z_c}{z_0}$. In order to expand the gamma functions, we need to work in the approximation where $\frac{z_*}{z_0}\ll 1$ and $\frac{z_c}{z_0}\ll 1$. The first limit indicates that in the bulk theory, the turning point of the string is considerably far from the IR cutoff $z_0$ and therefore closer to the boundary which we refer to it as the "high energy limit". The latter limit, which is the product of two ratios $\frac{z_*}{z_0}$ and $\frac{z_c}{z_*}$ suggests that the ratio $\frac{z_c}{z_*}$ does not have to be small as long as the other ratio satisfies the limit. This implies that the deformation parameter can satisfy $z_*\lesssim z_c$ as long as $\frac{z_c}{z_0}\ll 1$. On the field theory side, this corresponds to $l\Lambda_0 \ll 1$ and $\tilde{\lambda} \Lambda_0 \ll 1$. We are thus working within the limit where the energy scale introduced in the QCD-like theory by the warp coefficient in the bulk dual metric is significantly smaller than the energy scale of the probe meson and field theory deformation parameter. Expanding the gamma functions in \eqref{lrelation} leads to 
\begin{equation}\label{lzeroT}
	\begin{aligned}
		l=2z_* ~a_1 & \bigg\{ 1+\frac{a_2}{a_1}\left(\frac{z_*}{z_0}\right)^2+\frac{a_3}{a_1}\left(\frac{z_*}{z_0}\right)^4
		-\frac{1}{3a_1}\left(\frac{z_c}{z_*}\right)^3-\frac{1}{3a_1}\left(\frac{z_c}{z_*}\right)^3\left(\frac{z_*}{z_0}\right)^2
		-\frac{1}{6a_1}\left(\frac{z_c}{z_*}\right)^3\left(\frac{z_*}{z_0}\right)^4\\
		&+\frac{1}{5a_1}\left(\frac{z_c}{z_*}\right)^5\left(\frac{z_*}{z_0}\right)^2
		+\frac{1}{5a_1}\left(\frac{z_c}{z_*}\right)^5\left(\frac{z_*}{z_0}\right)^4\bigg\}\;,
	\end{aligned}
\end{equation}
where $a_i$ are positive numerical coefficients which only depend on the field theory spacetime dimension, presented in \eqref{a_i}. Appendix \ref{app2} gives more details on this expansion. Note that in this relation, $l$ is an expansion in terms of the parameters $\frac{z_c}{z_*}$ and $\frac{z_*}{z_0}$. We previously mentioned that we are working within the limit where $\frac{z_*}{z_0}\ll 1$ and $\frac{z_c}{z_0}\ll 1$ while ensuring that $z_c\lesssim z_*$. To obtain the turning point $z_*$ in terms of $l$ and other bulk or field theory parameters, we need to solve it perturbatively in terms of expansion parameters in \eqref{lzeroT}. To ensure the perturbation works properly, we further restrict the third limit and work with $z_c\ll z_*$, corresponding to $\frac{\tilde{\lambda}}{l}\ll1$, which we call the "small deformation limit". Therefore, we obtain 
\begin{equation}\label{zerotemp_turningpoint}
	\begin{aligned}
		z_*=\frac{l}{2a_1}&\bigg\{1-\frac{a_2}{4 a_1^3}\left(\frac{l}{z_0}\right)^2+\frac{3 a_2^2-a_1 a_3}{16 a_1^6}\left(\frac{l}{z_0}\right)^4+
		\frac{8a_1^2}{3}\left(\frac{z_c}{l}\right)^3+\frac{2(a_1-a_2)}{3a_1}\left(\frac{z_c}{l}\right)^3\left(\frac{l}{z_0}\right)^2 \\
		&+\frac{a_1^2+34a_2^2-6a_1 a_2-12a_1 a_3}{12a_1^4}\left(\frac{z_c}{l}\right)^3\left(\frac{l}{z_0}\right)^4
		-\frac{8 a_1^2}{5}\left(\frac{z_c}{l}\right)^5\left(\frac{l}{z_0}\right)^2
		-\frac{2(a_1+a_2)}{5a_1}\left(\frac{z_c}{l}\right)^5\left(\frac{l}{z_0}\right)^4\bigg\}.
	\end{aligned}
\end{equation}
Using the same systematic expansion for \eqref{energy_zerotemp}, we can derive a similar expansion for the energy of the meson state in the small deformation limit and high-energy region, which can be found in appendix \ref{app2}, relations \eqref{EzeroT1} and \eqref{EzeroT2}. Equation \eqref{EzeroT2} is derived from \eqref{EzeroT1} by replacing \eqref{zerotemp_turningpoint} with the turning point $z_*$. Using the numerical values of the coefficients, we can express the quark-antiquark energy as 
\begin{equation} \label{zerotemp_energy}
		E_{q\bar{q}}=0.318\frac{R^2}{\alpha^\prime z_c}+V_{q\bar{q}},
\end{equation}
where the first term represents the rest mass of the quark and antiquark in the probe meson, considering the finite UV cutoff, and $V_{q\bar{q}}$ denotes the desired potential energy between the static quark and antiquark pair:
\begin{equation}\label{QCD_zeropotential}
	\begin{aligned}
     V_{q\bar{q}}(l,l\Lambda_0,\frac{\tilde{\lambda}}{l})&= \frac{1}{\alpha^\prime l} \bigg\{-0.228+0.174\left(l\Lambda_0\right)^2+
		0.001\left(l\Lambda_0\right)^4-0.119\left(l\Lambda_0\right)^2\left(\frac{\tilde{\lambda}}{l}\right)\\
		&+\left(0.046+0.071\left(l\Lambda_0\right)^2+0.055\left(l\Lambda_0\right)^4\right)\left(\frac{\tilde{\lambda}}{l}\right)^3
		-\left(0.008\left(l\Lambda_0\right)^2+0.018\left(l\Lambda_0\right)^4\right)\left(\frac{\tilde{\lambda}}{l}\right)^5\bigg\} \;,
	\end{aligned}
\end{equation}
where to simplify the equation, we have set $G_N=R=1$ and have used holographic dictionary to convert bulk parameters $z_c$ and $z_0$ to the field theory parameters $\tilde{\lambda}$ and $\Lambda_0$. Appendix \ref{app2} provides the details of the calculations. Here we mention some results from the equation \eqref{QCD_zeropotential} as follows:

{\bf{First}}, let's consider $\frac{\tilde{\lambda}}{l}\rightarrow 0$ and $l\Lambda_0$ to be finite and small. This limit isolates the effect of the non-conformality parameter introduced by the warped geometry. The leading term, which is proportional to $1/l$, describes a Coulomb-like interaction, consistent with the conformal behaviour expected in the ultraviolet or small-distance regime of the dual field theory. It reflects the dominance of perturbative gauge dynamics. The next-to-leading-order term, which grows linearly with $l$, originates from the exponential deformation of the background geometry through the parameter $c$, which breaks conformal invariance and introduces a confining scale. This is in exact agreement with that obtained in \cite{Lezgi_2021}. The corrections arising solely from non-conformality enter the potential energy with a positive sign and appear at odd orders in the separation distance $l$. Therefore, they strengthen the confining character of the potential, as expected.

{\bf{Second}}, we consider $l\Lambda_0\rightarrow 0$ and $\frac{\tilde{\lambda}}{l}$ to be finite and small. 
Within this range of parameters, we neglect corrections associated with the non-conformality expansion parameter and focus instead on how corrections coming from deformation affect the interquark potential. We observe that the first- and fifth-order terms in $\frac{\tilde{\lambda}}{l}$ vanish, leaving the third-order term as the leading deformation-induced correction. This positive correction term modifies the Coulombic part of the potential and is particularly significant at small separation distances. This implies that increasing the deformation parameter $\frac{\tilde{\lambda}}{l}$ reduces the magnitude of the attractive potential and hence weakens the Coulombic interaction between the quark and antiquark, when the effect of the non-conformal parameter introduced in the IR is neglected.
 
{\bf{Third}},
returning to the general form of the potential in \eqref{QCD_zeropotential}, we identify two distinct types of corrections. Terms involving odd powers of the separation distance $l$ arise exclusively from the non-conformal effects and modify the linear contribution associated with confinement. By contrast, terms originating from the irrelevant deformation of the field theory, either alone or in combination with non-conformal effects, produce only corrections that are constant or inversely proportional to even powers of the interquark distance. These modify the Coulombic part of the potential. Thus, the two types of corrections affect different aspects of interquark interaction.

\begin{figure}[ht]
	\centering
	\includegraphics[scale=1.0]{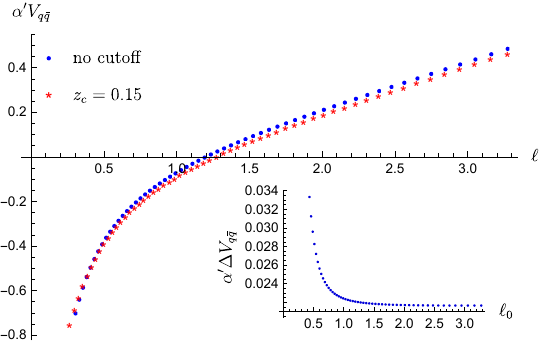}
	\caption{The quantity $\alpha^\prime V_{q\bar{q}}$ is plotted with respect to the interquark separation $l$. The blue curve represents the potential in the absence of a radial cutoff, while the red curve corresponds to a finite radial cutoff. The inset simply shows the difference between the two potentials, $(\alpha^\prime\Delta V_{q\bar{q}})$, which is defined as $V_{\text{zero cutoff}}-V_{\text{non-zero cutoff}}$, as a function of the separation distance $l_0$. $l_0$ denotes the separation in the zero-cutoff case. At larger separations, this difference approaches a constant, reflecting the linear confining behaviour of the potential. Note that we have set $R=1$ and $c=0.9~GeV^2$. The turning point is varied over the range $0.25<z_*<1.24$.}
	\label{fig:zerotempP}
\end{figure}
These results are illustrated numerically in \figurename\ref{fig:zerotempP}, which shows the potential energy with respect to the separation distance for different values of the radial cutoff in the bulk geometry, or equivalently, the corresponding $T\bar{T}$ deformation parameter in the dual QCD-like field theory. Following the phenomenologically motivated model of \cite{Andreev_2006}, we have set the non-conformal parameter $c=0.9 ~GeV^2$. 
The plot clearly shows how the $T\bar{T}$ deformation parameters $\tilde{\lambda}$, together with the non-conformal parameter $c$, affect both the Coulombic and linear contributions to the interquark potential. As can be seen, for a fixed separation distance $l$, the potential energy decreases as the radial cutoff is introduced. Note that to plot this result, we have used the relation \eqref{lzeroT} for the separation distance, which is itself given as an expansion in terms of the aforementioned parameters. 

The figure illustrates that the combined effects of the deformation parameter, the UV non-conformal irrelevant deformation, and the IR non-conformality parameter $c$ or $\Lambda_0$ are more significant at small interquark separation distances. Owing to the negative sign of the potential in the Coulombic regime, these corrections increase the magnitude of the potential and therefore the electromagnetic attraction between quark and anti-quark. At larger separations, where the potential exhibits linear confinement, the decrease in the magnitude of the potential becomes almost constant with respect to the separation distance, indicating a reduction in the binding energy of the quark-antiquark pair. Furthermore, we can see that due to these effects, the transition between the Coulombic and linear parts of the potential happens at larger values of the interquark separation distances. In the next subsection we add the thermal effect and see how these results might modify.

 \subsection{Potential Energy at Finite Temperature}\label{subsec4-2}
In this section, we examine the effect of $T\bar{T}$ deformation on the meson potential energy at finite temperature using the metric introduced in \eqref{MBH} and the analytical methods presented in the previous section. To proceed, we first write the action which is
\begin{equation}\label{NG_finitetemp}
S_{NG}=\frac{2 R^2 \tau}{2\pi \alpha^\prime}\int_{z_c}^{z_*} dz~ \frac{h(z)}{z^2}~\sqrt{1+f(z){x^\prime}^2} \;.
\end{equation}
Since the action does not explicitly depend on $x$, its equation of motion results in a conservation equation. Similar to the previous section, this equation can help us express $l$, the quark-antiquark separation distance, in terms of bulk variables as
\begin{equation}\label{finiteTdistance}
      l=2 z_{*} \int_{u_c}^{1}~\frac{u^2 \sqrt{f(z_*)}~\exp{\left[(1-u^2)\left(\frac{z_*}{z_0}\right)^2\right]}}
      {f(u)\sqrt{1-\frac{f(z_*)}{f(u)}u^4~\exp{\left[2(1-u^2)~\left(\frac{z_*}{z_0}\right)^2\right]}}}~du~,
\end{equation}
where $f(u)=1-\left(\frac{z_*}{z_H}\right)^4 u^4$ and according to the change of variable  $z=u z_*$ we have $f(z_*)=f(u=1)$. To obtain the energy of this configuration, we follow a similar approach to the derivation of equation \eqref{general_zerotemp_V} and substitute the equation of motion for $x$ into the action \eqref{NG_finitetemp}. This gives the quark-antiquark energy at a nonzero temperature as 
\begin{equation}\label{finiteTenergy}
	E_{q\bar{q}}=\frac{R^2}{\pi \alpha^\prime z_*} \int_{u_c}^{1}~\frac{u^{-2} \exp{\left[u^2\left(\frac{z_*}{z_0}\right)^2\right]}}
	{\sqrt{1-\frac{f(z_*)}{f(u)}u^4~\exp{\left[2(1-u^2)~\left(\frac{z_*}{z_0}\right)^2\right]}}}~du~.
\end{equation}
Note that the integrals in these results cannot be solved analytically. However, the square roots in the denominators of the integrands in equations \eqref{finiteTdistance} and \eqref{finiteTenergy} can be expanded using a binomial expansion, which gives 
\begin{equation}\label{distance_finitetemp}
   	l=2 z_{*} \sum_{k=0}^{\infty}\frac{\Gamma(k+\frac{1}{2})}{\sqrt{\pi}\Gamma(k+1)}f(z_*)^{k+\frac{1}{2}}\int_{u_c}^{1}~\frac{u^{4k+2}}
   {f(u)^{k+1}}~\exp{\left[(2k+1)(1-u^2)\left(\frac{z_*}{z_0}\right)^2\right]}~du~,
\end{equation}
and 
\begin{equation}\label{potential_finitetemp}
	E_{q\bar{q}}=\frac{R^2}{\pi \alpha^\prime z_*} \sum_{k=0}^{\infty}\frac{\Gamma(k+\frac{1}{2})}{\sqrt{\pi}\Gamma(k+1)}f(z_*)^k\int_{u_c}^{1}~\frac{u^{4k-2}}
	{f(u)^k}~\exp{\left[(2k+(1-2k)u^2)\left(\frac{z_*}{z_0}\right)^2\right]}~du~.
\end{equation}
Despite these expansions, the integrals cannot be evaluated analytically in a closed form.  Therefore, we need to impose additional assumptions that allow us to develop a systematic expansion and obtain analytic results. Specifically, we consider a regime in which the dimensionless parameter $z_*/z_H \ll1$. This parameter enters the integrands through the blackening function $f(u)$. In terms of the dual field theory parameters, this corresponds to the limit $Tl \ll 1$, which we refer to as the low-temperature limit. In the next subsection, we explore this range of parameters in detail and investigate the behaviour of the interquark potential in this limit. 

    \subsubsection{Low Temperature Limit}\label{subsubsec4-2-1}
In this section, we aim to examine the low-temperature behaviour of the meson potential, $Tl\ll 1$, in the presence of $T\bar{T}$ deformation. In terms of the bulk dual parameters, this regime is equivalent to the $z_*/z_H\ll 1$ limit, which, as discussed in the previous section, allows for analytical solutions to the integrals \eqref {distance_finitetemp} and \eqref {potential_finitetemp} in terms of Gamma functions.  Since the expansion procedure follows the same pattern for both quantities, we present here the result for the separation distance $l$ and refer the reader to Appendix \ref{app2} for more details on the potential energy. In this limit, the separation distance can be expressed in terms of Gamma functions as
\begin{equation}\label{lT}
	\begin{aligned}
		l&=2 z_{*} \sum_{k=0}^{\infty}\sum_{n=0}^{\infty}\frac{\Gamma(k+\frac{1}{2})\Gamma(k+n+1)}{2\sqrt{\pi}\Gamma(k+1)^2 ~\Gamma(n+1)} f(z_*)^{k+\frac{1}{2}} \left(\frac{z_*}{z_H}\right)^{4n} ~\exp{\left[(2k+1)\left(\frac{z_*}{z_0}\right)^2\right]} \left(\frac{z_*}{z_0}\right)^{-4k-4n-3}\times\\
		&(1+2k)^{-2k-2n-\frac{3}{2}} \left\{\Gamma\left(\frac{3}{2}+2n+2k,\left(\frac{z_*}{z_0}\right)^2\left(\frac{z_c}{z_*}\right)^2~(1+2k)\right)-\Gamma\left(\frac{3}{2}+2n+2k,\left(\frac{z_*}{z_0}\right)^2~(1+2k)\right)\right\}. 
	\end{aligned}
\end{equation}
The corresponding expression for the potential energy is given in \eqref{ET}. To obtain explicit expressions for the Gamma functions, we have to make additional assumptions, which lead to working in the high-energy $\frac{z_*}{z_0}\ll 1$ and small-deformation $\frac{z_c}{z_*}\ll 1$ limits, similar to the previous section. Under these assumptions, \eqref{lT} can be solved perturbatively for the turning point $z_*$. The resulting expansion of $z_*$ has a structure similar to that of the the zero-temperature case \eqref{zerotemp_turningpoint}, but with an additional dimensionless expansion parameter $l/z_H$ that accounts for finite-temperature corrections. To avoid cluttering the text, we refer the reader to \eqref{zs_lowtemp} for the explicit expression for $z_*$ and outline only the main steps of the derivation here.

To obtain the perturbative expansion for the energy of a quark-antiquark pair, we apply the same procedure, taking the combined high-energy, small-deformation and low-temperature limits. The result is presented in \eqref{EexpansionT}. Finally, substituting the perturbative expression for  $z_*$ from \eqref{zs_lowtemp} into the energy expansion, we can express the energy and hence the potential in terms of the dual field theory parameters as    
\begin{equation}
	\begin{aligned}
		&E_{q\bar{q}}=0.318\frac{R^2}{\alpha^\prime z_c}
		+V_{q\bar{q}}~, 
	\end{aligned}
\end{equation}
where the first term is the quark rest mass term and the quark-antiquark potential is
\begin{equation}\label{QCD_finitepotential}
	\begin{aligned}
		 V_{q\bar{q}}
		&=\frac{1}{\alpha^\prime l}\bigg\{-0.228+0.174\left(l\Lambda_0\right)^2+
		0.001\left(l\Lambda_0\right)^4
		-0.119\left(l\Lambda_0\right)^2\left(\frac{\tilde{\lambda}}{l}\right)\\
		&+\bigg(0.046+0.071\left(l\Lambda_0\right)^2
		+0.055\left(l\Lambda_0\right)^4\bigg)\left(\frac{\tilde{\lambda}}{l}\right)^3
		-\left(0.008\left(l\Lambda_0\right)^2+0.018\left(l\Lambda_0\right)^4\right)\left(\frac{\tilde{\lambda}}{l}\right)^5\\	
		&+\left(lT\right)^4\bigg[-3.246
		+1.165\left(l\Lambda_0\right)^2
		-0.432\left(l\Lambda_0\right)^4+\bigg(-1.338
		+0.857\left(l\Lambda_0\right)^2
		-1.802\left(l\Lambda_0\right)^4\bigg)\left(\frac{\tilde{\lambda}}{l}\right)^3\\
		&+\bigg(0.815\left(l\Lambda_0\right)^2
		+1.193\left(l\Lambda_0\right)^4\bigg)\left(\frac{\tilde{\lambda}}{l}\right)^5
		\bigg]\bigg\}.
	\end{aligned}
\end{equation}
%
The result has a similar structure to the zero-temperature potential in \eqref{QCD_zeropotential}, but includes additional terms originating from the finite-temperature effects in the low-temperature regime. Some remarks on this result are in order:

{\bf{First}}, let's consider $lT\rightarrow 0$, while $l\Lambda_0$ and $\frac{\tilde{\lambda}}{l}$ are finite and small. This limit corresponds to the zero-temperature interquark potential, equation \eqref{QCD_zeropotential}, obtained in the previous section. 

{\bf{Second}}, we consider $\frac{\tilde{\lambda}}{l}\rightarrow 0$, while $l\Lambda_0$ and $lT$ remain finite and small. This eliminates terms proportional to $\frac{\tilde{\lambda}}{l}$, leaving the well-known Coulomb potential as the leading contribution, with the rest of the corrections appearing at odd integer powers of the separation distance $l$. This shows that the combined effect of the temperature and non-conformality becomes significant in the confining regime of the interquark potential. In particular, the exclusive thermal correction is negative and gives rise to a substantial reduction in the potential in this regime. By contrast, the corrections arising solely from non-conformality are predominantly positive. The competition between these contributions can therefore lead to an overall decrease in the potential at large separations.

{\bf{Third}}, we consider $l\Lambda_0\rightarrow 0$, while $\frac{\tilde{\lambda}}{l}$ and $lT$ are finite and small. Ignoring non-conformal corrections, the finite cutoff or equivalently, field theory deformation effect, enters through two types of terms. The third-order term in the expansion parameter $\frac{\tilde{\lambda}}{l}$ contributes to the Coulombic part of the potential, as in the zero-temperature case. However, the term combining deformation and thermal corrections gives rise to a negative constant, which lowers the overall value of the potential.

{\bf{Fourth}}, for the terms in the potential that are independent of temperature, the discussion of the zero-temperature case remains applicable. In the presence of finite temperature, however, the terms involving both deformation and thermal effects do not produce corrections inversely proportional to the interquark separation. Instead, temperature causes the non-conformal and deformation corrections to give rise to terms in the potential that are either constant or proportional to integer powers of $l$. Note that the leading $1/l$ term in the potential that signifies ultraviolet conformal behaviour remains unaffected by thermal effects at short distances. Therefore we expect to see the major effect of the corrections in the confining regime of the quark-antiquark potential. 
%

\begin{figure}[ht]
	\includegraphics[scale=0.84]{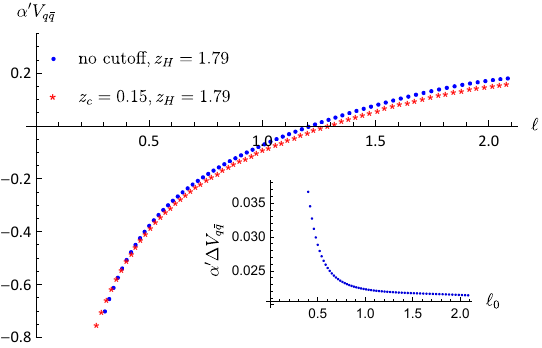}
	\includegraphics[scale=0.84]{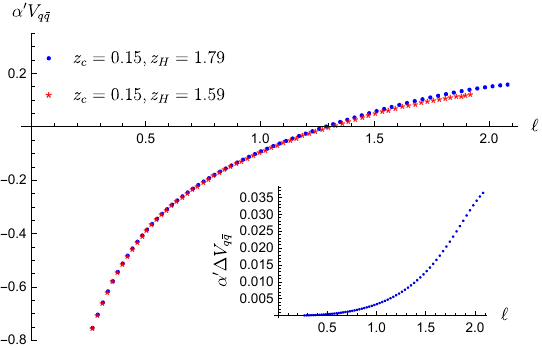}
	\caption{$\alpha^\prime V_{q\bar{q}}$ is plotted with respect to the interquark separation $l$.
		\textbf{Left:} The temperature is held fixed. The potential is compared for the two cases of no cutoff (blue curve) and finite cutoff (red curve). The inset simply shows the difference in the magnitudes of the two potentials, $(\alpha^\prime\Delta V_{q\bar{q}})$, as a function of the separation distance $l_0$, where $l_0$ denotes the separation in the zero-cutoff case. Note that the potential difference is defined as $V_{\text{blue}}-V_{\text{red}}$. \textbf{Right}: $\alpha^\prime V_{q\bar{q}}$ is plotted with respect to $l$ for two different values of event horizon or correspondingly $1/T$, and a fixed finite cutoff. The inset shows the difference in the magnitudes of the two potentials, $(\alpha^\prime\Delta V_{q\bar{q}})$, as a function of the separation distance $l$, where $l$ denotes the separation at the fixed value of the cutoff. Note that we have set $R=1$ and $c=0.9 GeV^2$.}
	\label{fig:fixedtemp}
\end{figure}

These results are presented numerically in \figurename\ref{fig:fixedtemp}, which shows the potential energy with respect to the interquark separation distance $l$ for different values of the deformation parameter and temperature. The left panel illustrates the effect of the finite radial cutoff, or $T\bar{T}$ deformation, on the potential at fixed temperature. As in the zero-temperature case, the result confirms that introducing the deformation in the field theory reduces the potential, with its effect being particularly significant in the Coulombic regime. In the right panel, the non-conformal or deformation parameter is held fixed while the temperature is increased. The figure shows that the potential decreases at fixed $l$, with a more pronounced reduction at larger separation distances. This behaviour is due to the growing contribution of terms proportional to integer powers of $l$. We can also see that, as in the zero-temperature case, the crossover between Coulombic and linearly confining regimes of the potential shifts towards larger values of $l$. 

      \subsubsection{High Temperature Limit}\label{subsubsec4-2-2}
      
The high-temperature regime, characterized by $Tl\gg 1$, corresponds to the limit $z_* \rightarrow z_H$ in terms of the bulk parameters. In this limit $f(z_*)=1-\left(\frac{z_*}{z_H}\right)^4\rightarrow 0$. Consequently, the expression in the equation \eqref{distance_finitetemp} vanish at leading order. This indicates that the expansions done in the previous section are no longer valid and must be modified. Hence, we do not consider this limit in the present work.


\section{Confinement/Deconfinement Phase Transition}\label{sec5}

In section \ref{sec4}, we noted that the quark-antiquark potential energy has a linear dependence on the separation distance, indicating confinement in the theory. We observed that the distance $l$, as in \eqref{general_zerotemp_L}, remains real if $z_*<z_0$. This gives the maximum value for the turning point $z_*=\sqrt{{2}/{c}}$, if $c\neq 0$. On the other hand, at finite temperature the turning point is bounded by $z_*<z_H$ in the limit $c\rightarrow 0$. Therefore, there are two upper limits in the radial direction in the finite-temperature case, and they play key roles in understanding the phase transition in the low-temperature limit.

To better understand the temperature dependence of the phase transition, we examine the expression for the interquark separation distance in \eqref{finiteTdistance} in more detail. By plotting the integrand with respect to u, we observe that it reaches its maximum near $u\sim 1$, where $z\rightarrow z_*$. Furthermore, since the integrand is an increasing function of $z_*$, the limit $u\rightarrow 1$ is the large separation-distance limit. In this region, the integral is dominated by the leading term of the integrand, allowing us to write it in the following form,
\begin{equation}
l=\frac{2z_*}{\sqrt{\left(1-\left(\frac{z_*}{z_0}\right)^2\right)\left(1-\left(\frac{z_*}{z_H}\right)^4\right)}}\int_{\frac{z_c}{z_*}}^{1} du \frac{1}{2\sqrt{(1-u)}}~,
\end{equation}
which leads to
\begin{equation}\label{largelimitL}
l=2z_* \frac{\sqrt{1-\frac{z_c}{z_*}}}{\sqrt{\left(1-\left(\frac{z_*}{z_0}\right)^2\right)\left(1-\left(\frac{z_*}{z_H}\right)^4\right)}}~.
\end{equation}
 Similarly, the relation for the meson energy \eqref{finiteTenergy} can be written in this limit. Therefore, using \eqref{largelimitL} the energy in terms of the separation distance becomes
%
 \begin{equation}\label{largelE}
	E_{q\bar{q}}=\frac{R^2}{2\pi \alpha^\prime} \frac{exp\left(\frac{z_*}{z_0}\right)^2}{z_*^2} \sqrt{1-\left(\frac{z_*}{z_H}\right)^4} ~l~.
\end{equation} 
The coefficients multiplying the separation distance $l$ can be interpreted as an effective string tension at finite temperature \cite{Andreev_2007}. This result indicates that in the limit $z\rightarrow z_*$, or the large quark-antiquark separation-distance limit, the energy depends linearly on $l$. Furthermore, the energy shows no explicit dependence on the cutoff parameter $z_c$, and the effect of $T\bar{T}$ deformation enters only through the separation distance.

 This effective tension vanishes in the limit where $z_*\rightarrow z_0$ and $z_0\rightarrow z_H$, indicating that the connected string configuration splits into two disjoint vertical strings extending from the cutoff to the bottom of modified AdS spacetime, near the black hole horizon $z_H$. This configuration signals the transition to the deconfined phase where the quark-antiquark pair dissociates. The two disconnected strings can then be interpreted as representing the rest masses of the static quark and antiquark \cite{casalderrey2014gauge}. Consequently, the $z_0 \rightarrow z_H$ limit identifies the confinement-deconfinement transition with the critical temperature given by $T_c\rightarrow \frac{\Lambda_0}{\pi\sqrt{2}}$, in agreement with the result obtained in \cite{Andreev_2007}. Since the effective string tension contains no explicit dependence on the radial cutoff, the critical temperature does not change by the $T\bar{T}$ deformation.

\section{Numerical Results}	\label{sec6}
So far we have discussed how the separation distance between a quark-antiquark pair and their potential energy are modified by introducing a $T{\bar{T}}$ deformation in the field theory or, equivalently, a radial cutoff in the bulk theory. This analysis has been done analytically in the small-deformation and low-temperature limits. In this section, we numerically evaluate the interquark separation distance and the potential at both zero and finite temperature. We then compare the numerical results with the perturbative analytical results derived in the previous sections within the same regime of parameters. 
\begin{enumerate}
\item[A. ] {potential energy between quark and antiquark pair at zero temperature:}\\
\begin{figure}[ht]
	\includegraphics[scale=0.94]{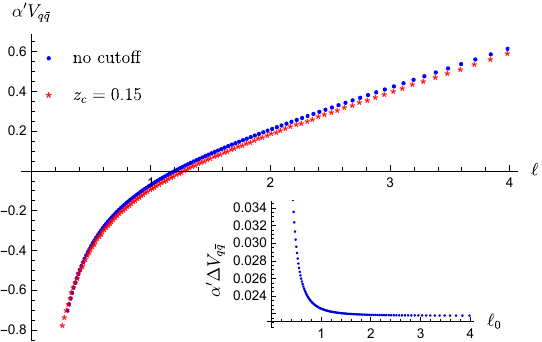}
	\includegraphics[scale=0.94]{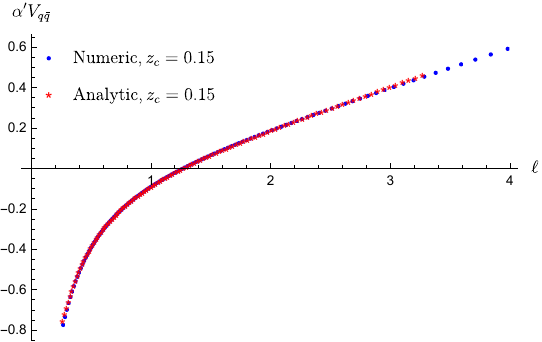}
	\caption{\textbf{Left:} $\alpha^\prime V_{q\bar{q}}$ is plotted with respect to $l$. The blue and the red curves are the potential energy at zero and finite cutoffs, respectively. The inset shows the difference between the potentials $\alpha^\prime\Delta V_{q\bar{q}}$ with respect to $l_0$, where $\Delta V=V_{\text{blue}}-V_{\text{red}}$. \textbf{Right:}  It shows the consistency between the numerical and analytical results for the meson potential energy at a fixed cutoff. Note that we have set $R=1$}
	\label{fig:zerotempN}
\end{figure}\\
To numerically evaluate the potential energy, we first substitute the range $0.25<z_*<1.39$ for the turning point into \eqref{general_zerotemp_L} to calculate the corresponding separation distance $l$. We then use these values of $l$ and their corresponding $z_*$ to evaluate \eqref{general_zerotemp_V} and obtain the numerical meson potential. The results have been shown in \figurename\ref{fig:zerotempN}. In the left panel, the potential energy is plotted with respect to the separation distance for both the zero and the finite-cutoff cases. As expected from our analytical results, introducing a finite cutoff reduces the meson potential at a given separation distance. The inset below the main plot clearly shows the decrease in the potential energy with respect to $l_0$, where $l_0$ denotes the separation distance in the absence of a cutoff. We observe that the potential energy difference between zero and finite cutoff approaches a constant in the large-separation limit, where the potential exhibits linear confinement. This behaviour is consistent with our analytical findings shown in \figurename\ref{fig:zerotempP}. 

Note that the numerical calculation covers larger values of $l$ since the small-deformation and high-energy limits are not imposed. This can be clearly seen in the right panel of \figurename\ref{fig:zerotempN} where both the numerical and analytical results for the meson potential energy are compared at a fixed cutoff. The two curves are in good agreement within the range of validity of the analytical approximations. However, since the analytical expression was derived in the high-energy and small-deformation limits, its result is restricted to a smaller range of the values of the turning point and, consequently, the separation distances. Therefore, the analytical curve (red) does not extend over the entire range covered by the numerical curve (blue).

\item[B. ] {potential energy between quark and antiquark pair at finite temperature:}\\
\begin{figure}[ht]
	\includegraphics[scale=0.64]{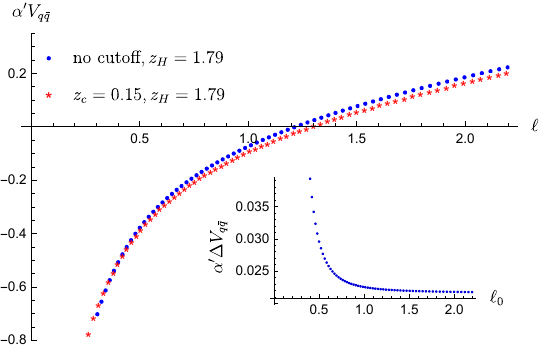}
	\includegraphics[scale=0.64]{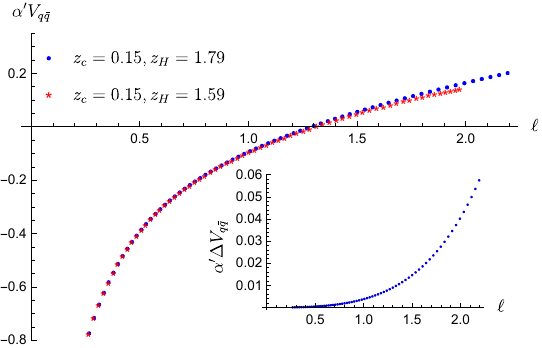}
	\includegraphics[scale=0.64]{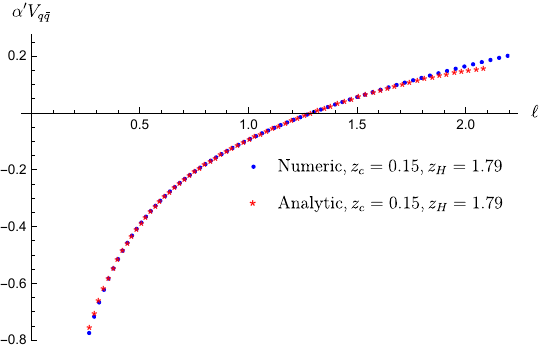}
	\caption{\textbf{Left:} $\alpha^\prime V_{q\bar{q}}$ is plotted with respect to $l$. The blue(red) curve is the potential energy at zero(finite) cutoff. The inset shows the difference between the magnitudes of potentials $(\alpha^\prime\Delta V_{q\bar{q}})$ with respect to $l_0$. \textbf{Middle:}$\alpha^\prime V_{q\bar{q}}$ is plotted with respect to $l$ for two different values of the event horizon (temperature) at a fixed finite cutoff. \textbf{Right:} It shows the consistency between the numerical and analytical results of the meson potential energy at a fixed cutoff and temperature. Note that we have set $R=1$}
	\label{fig:tempN}
\end{figure}\\
The numerical results for the potential energy at finite temperature are obtained following the same steps as in part A. We first consider the range $0.25<z_*<1.24$ for the turning point and substitute these values into \eqref{finiteTdistance} to calculate the corresponding separation distance $l$. We then substitute these resulting values of $l$ and their corresponding $z_*$ in \eqref{finiteTenergy} to produce the numerical potential energy at finite $T$. The results are plotted in \figurename\ref{fig:tempN}. The left panel compares the numerical potential energies at fixed temperature for the zero (blue) and finite (red) cutoff. As in the zero-temperature case, introducing a finite cutoff reduces the potential energy at a given value of $l$. This is consistent with the results of analytical calculations presented in the left panel of \figurename\ref{fig:fixedtemp}. The inset below the left-panel main plot shows this decrease in the potential energy difference for different values of the separation distance at zero cutoff, $l_0$. 

In the middle panel, the cutoff remains fixed, and the potential energy is plotted for different values of temperature. As we expected from the analytical results, the potential energy decreases as the temperature increases, in agreement with the analytical results presented in the left panel of \figurename\ref{fig:fixedtemp}. The inset below the middle panel further shows that the temperature dependence of the potential becomes more pronounced at larger separation distances. Comparing the left and middle panels of \figurename\ref{fig:tempN} reveals that the effects of the cutoff and temperature become significant in different regimes of the quark-antiquark separation distance. This distinction is also reflected in the analytical expression for the potential in \eqref{QCD_finitepotential}, where the temperature-dependent corrections involve higher powers of the separation distance. 

Finally, the right panel of \figurename\ref{fig:tempN} compares the analytical and numerical results for the meson potential at fixed cutoff and temperature directly. It shows good agreement between analytical and numerical findings within the valid range of perturbative analytical approximations. However, the deviation becomes apparent at larger values of $l$, where the assumptions underlying the analytical expansions, namely the low-temperature and small-deformation limits, are no longer valid. 
\end{enumerate}


\section{Concluding Remarks}\label{sec7}
In this study, we focused on the holographic description of QCD-like theories and investigated the effect of the generalized $T\bar{T}$ deformation on the potential energy of a static quark-antiquark pair, as described by the holographic Wilson loop. To this end, we implemented the $T\bar{T}$ deformation in the holographic QCD model characterized by a non-conformal scale, which was introduced through a warp factor in the asymptotically AdS gravitational background. We discussed in detail how the deformation can be consistently incorporated into such a non-conformal theory and derived the corresponding energy-momentum tensor. 

We then calculated the potential energy of a heavy quark-antiquark pair at both zero and finite temperature using analytical and numerical methods. We showed that the two results are in good agreement within the range of validity of analytical approximations. We observe that both the temperature and deformation reduce the potential energy. In the Coulombic range or at short separation distances, this reduction corresponds to a more attractive interaction. In contrast, in the linearly confining regime, a lower potential energy at a fixed interquark separation implies that less energy is required to dissociate the quark-antiquark pair.  

An interesting observation is that the effect of the finite cutoff, or equivalently the deformation parameter, is more significant in the Coulombic regime of the potential, whereas the temperature has a stronger influence in the linearly confining regime. We also find that both temperature and the deformation parameter affect the separation distance at which the linear behaviour of the potential overcomes the Coulombic behaviour, shifting it towards larger separation distances compared to the zero-temperature and zero-cutoff cases. However, we find that the effect of the deformation parameter on this separation distance is more pronounced than that of the temperature. 

The presence of the deformation parameter, or equivalently a non-zero cutoff, introduces a characteristic energy scale into the theory which gives rise to nonlocal features. These features manifest themselves in the quark-antiquark potential energy through terms involving inverse powers of $l$, which modify the coulombic behaviour. The point worth mentioning is that the interquark separation distance can not be taken to zero. The finite cutoff imposes a minimum separation, so the quark and antiquark can not approach each other more closely than the scale set by the cutoff, due to the nonlocal effects. 

We also examined the behaviour of the potential energy near the confinement-deconfinement phase transition. We found that, in the large separation limit, the potential energy has no explicit dependence on the deformation parameter. Instead, the effect of the deformation enters only through the quark-antiquark separation distance. Furthermore, the critical temperature does not change with the deformation parameter and is determined only by the non-conformal scale of the theory.

In summary, our analytical and numerical results capture qualitative features of the QCD interquark potential across different regimes of approximations. The $T\bar{T}$ deformation in this background provides a natural framework for incorporating finite-cutoff and confinement effects in holography. As discussed in this paper, the QCD model we considered here is phenomenological. A natural extension of this work, which the authors leave for future investigation, would be to consider more realistic holographic QCD models where the non-conformality is introduced dynamically through a scalar field with a nontrivial potential in the bulk action. This would make it possible to investigate in greater detail how the $T\bar{T}$ deformation can be implemented in such non-conformal backgrounds and to evaluate the corresponding energy-momentum tensor. The interquark potential in such set-ups would also be worth exploring, in order to determine how the effects identified in the present work are modified in a more realistic holographic description of QCD.  

%
%


\section*{Acknowledgments}
	This work is based on research funded by the Iran National Science Foundation (INSF) under Project No. 99024816.
	

\appendix
\section{Mathematical Relations}\label{app1}

	In this appendix we present useful relations for our perturbative analysis.
	\begin{enumerate}
		\item {\textbf{Newton's binomial and trinomial expansion}}\;\; \\\\
		Newton's generalized binomial expansion when $\lvert y\rvert<\lvert x\rvert$  is given by
		\begin{equation}
			\begin{aligned}
				\left(x+y\right)^r&=\sum_{k=0}^{\infty} \binom{r}{k}\,x^{r-k}\,y^k\,,\\
				\left(x+y\right)^{-r}&=\sum_{k=0}^{\infty}(-1)^k \binom{r+k-1}{k}\,x^{-r-k}\,y^k\,.
			\end{aligned}
		\end{equation}
		Similarly the generalized trinomial expansion for $\lvert y+z\rvert<\lvert x\rvert$ is given by
		\begin{equation}
			\begin{aligned}
				\left(x+y+z\right)^r&=\sum_{k=0}^{\infty}\sum_{j=0}^{k} \binom{r}{k}\,\binom{k}{j}\,x^{r-k}\,y^{k-j}\,z^j\,,\\
				\left(x+y+z\right)^{-r}&=\sum_{k=0}^{\infty}\sum_{j=0}^{k}(-1)^k \binom{r+k-1}{k}\,\binom{k}{j}\,x^{-r-k}\,y^{k-j}\,z^j\,,
			\end{aligned}
		\end{equation}
		where $x,\,y,\,r\in \mathbb{R}\,$ and $r>0$. Note that for any real numbers $p$ and $q$ we have
		\begin{equation}
			\binom{p}{q}=\frac{\Gamma(p+1)}{\Gamma(q+1)\,\Gamma(p-q+1)}\,.
		\end{equation}
		%
 
  \item {\textbf{Incomplete gamma function expansion}}	\;\;\\\\
  
 Upper incomplete gamma function for $\mathfrak{Re}(n)>0$ and $z\in \mathbb{Re}$ is defined as
 \begin{equation}
 	\Gamma(n,z)=\int_{z}^{\infty}~e^{-t}~t^{n-1}~dt~,
 \end{equation}
 where using the gamma function series expansion we have
 \begin{equation}
 	\Gamma(n,z)=\Gamma(n)-\sum_{k=0}^{\infty} \frac{(-1)^k~z^{n+k}}{k!~(n+k)}~.
 \end{equation} 
 Also Exponential  integral(Ei) is defined for $\mathfrak{Re}(z)>0$ as 
 \begin{equation}
 	Ei(z)=-\int_{-z}^{\infty}~\frac{e^{-t}}{t}~dt~,
 \end{equation}
 where $Ei(z)$ may also be generalized to the following form
 \begin{equation}
 	E_n(z)=-\int_{1}^{\infty}~\frac{e^{-zt}}{t^n}~dt~.
 \end{equation}
 There is a connection between the $\Gamma(n,z)$ and $E_n(z)$ functions as
 \begin{equation}
 	E_n(z)=z^{(n-1)}~\Gamma(1-n,z)~.
 \end{equation}
	\end{enumerate}

\section{Detailed calculation of Potential Energy}\label{app2}

\begin{enumerate}
	
 \item[$\bullet$]\textbf{potential energy at zero temperature}: In section \ref{subsec4-1}, we obtained \eqref{QCD_zeropotential} for the meson potential at zero temperature in both the high-energy and the small-deformation limits. In this appendix, we present full details of the calculations. By integrating the relation \eqref{distance_zerotemp} we have 
 \begin{equation}\label{l_relation}
 	\begin{aligned}
 		l=2~z_* \sum_{n=0}^{\infty}\frac{\Gamma(n+\frac{1}{2})}{2\sqrt{\pi}~\Gamma(n+1)}&(1+2n)^{-2n-3/2}\left(\frac{z_*}{z_0}\right)^{-3-4n}~\exp{\left[(1+2n)\left(\frac{z_*}{z_0}\right)^2\right]}\\
 		&\times \left(~\Gamma\left(\frac{3}{2}+2n,\left(\frac{z_c}{z_*}\right)^2\left(\frac{z_*}{z_0}\right)^2(1+2n)\right)-\Gamma\left(\frac{3}{2}+2n,\left(\frac{z_*}{z_0}\right)^2(1+2n)\right)~\right)~.
 	\end{aligned}
 \end{equation}
Now we solve the equation for the separation distance, order by order, to find the turning point $z_*$ in terms of the bulk parameters. In the first incomplete gamma function, we can replace the expansion parameter with $\left(\frac{z_c}{z_0}\right)^2 \ll 1$. Then, by expanding each function separately and simplifying the result, we have
\begin{equation}
	\begin{aligned}
		l=2z_* \sum_{n=0}^{\infty}\frac{\Gamma(n+\frac{1}{2})}{\sqrt{\pi}~\Gamma(n+1)}&\exp{\left[(1+2n)\left(\frac{z_*}{z_0}\right)^2\right]}\times \bigg\{ \frac{1}{3+4n}
		\left(1-\left(\frac{z_c}{z_*}\right)^{3+4n}\right)\\
		&- \frac{1+2n}{5+4n}\left(\frac{z_*}{z_0}\right)^2
		\left(1-\left(\frac{z_c}{z_*}\right)^{5+4n}\right) +\frac{(1+2n)^2}{7+4n}\left(\frac{z_*}{z_0}\right)^4
		\left(1-\left(\frac{z_c}{z_*}\right)^{7+4n}\right)~\bigg\}~.
	\end{aligned}
\end{equation}
After expanding the exponential function, if we keep the parameters $\left(\frac{z_c}{z_*}\right)$ and $\left(\frac{z_*}{z_0}\right)$ up to the 5th and 4th orders, respectively, the separation distance simplifies to the following form
\begin{equation}
	\begin{aligned}
		l=2a_1 z_* &\bigg\{ 1+\frac{a_2}{a_1}\left(\frac{z_*}{z_0}\right)^2+\frac{a_3}{a_1}\left(\frac{z_*}{z_0}\right)^4
		-\frac{1}{3a_1}\left(\frac{z_c}{z_*}\right)^3-\frac{1}{3a_1}\left(\frac{z_c}{z_*}\right)^3\left(\frac{z_*}{z_0}\right)^2
		-\frac{1}{6a_1}\left(\frac{z_c}{z_*}\right)^3\left(\frac{z_*}{z_0}\right)^4\\
		&+\frac{1}{5a_1}\left(\frac{z_c}{z_*}\right)^5\left(\frac{z_*}{z_0}\right)^2
		+\frac{1}{5a_1}\left(\frac{z_c}{z_*}\right)^5\left(\frac{z_*}{z_0}\right)^4\bigg\}~,
	\end{aligned}
\end{equation}
where $a_i$ are some numerical coefficients:
\begin{equation}\label{a_i}
	\begin{aligned}
		a_1&=\sum_{n=0}^{\infty}\frac{\Gamma(n+\frac{1}{2})}{\sqrt{\pi}~\Gamma(n+1)(3+4n)}=0.599~,\\
		a_2&=\sum_{n=0}^{\infty}\frac{2\Gamma(n+\frac{1}{2})(1+2n)}{\sqrt{\pi}~\Gamma(n+1)(3+4n))(5+4n)}=0.356~,\\
		a_3&=\sum_{n=0}^{\infty}\frac{4\Gamma(n+\frac{1}{2})(1+2n)^2}{\sqrt{\pi}~\Gamma(n+1)(3+4n)(5+4n)(7+4n)}=0.215~.
	\end{aligned}
\end{equation}
Solving the equation for $l$ order by order in $z_*$ gives the turning point in terms of bulk parameters as
\begin{equation}
	\begin{aligned}
		z_*=&\frac{l}{2a_1}\bigg\{1-\frac{a_2}{4 a_1^3}\left(\frac{l}{z_0}\right)^2+\frac{3 a_2^2-a_1 a_3}{16 a_1^6}\left(\frac{l}{z_0}\right)^4+
		\frac{8a_1^2}{3}\left(\frac{z_c}{l}\right)^3+\frac{2(a_1-a_2)}{3a_1}\left(\frac{z_c}{l}\right)^3\left(\frac{l}{z_0}\right)^2 \\
		&+\frac{a_1^2+34a_2^2-6a_1 a_2-12a_1 a_3}{12a_1^4}\left(\frac{z_c}{l}\right)^3\left(\frac{l}{z_0}\right)^4
		-\frac{8 a_1^2}{5}\left(\frac{z_c}{l}\right)^5\left(\frac{l}{z_0}\right)^2
		-\frac{2(a_1+a_2)}{5a_1}\left(\frac{z_c}{l}\right)^5\left(\frac{l}{z_0}\right)^4\bigg\}.
	\end{aligned}
\end{equation}
Following the same steps to solve \eqref{energy_zerotemp}, we obtain a general relation for the interquark potential energy,
\begin{equation}
	\begin{aligned}
		E_{q\bar{q}}=\frac{R^2}{\pi z_* \alpha^\prime} \sum_{n=0}^{\infty}&\frac{\Gamma(n+\frac{1}{2})}{2\sqrt{\pi}~\Gamma(n+1)}(2n-1)^{-2n+1/2}\left(\frac{z_*}{z_0}\right)^{1-4n}~\exp{\left[2n\left(\frac{z_*}{z_0}\right)^2\right]}\\
		&\times \left(~\Gamma\left(2n-\frac{1}{2},\left(\frac{z_c}{z_*}\right)^2\left(\frac{z_*}{z_0}\right)^2(2n-1)\right)-
		\Gamma\left(2n-\frac{1}{2},\left(\frac{z_*}{z_0}\right)^2(2n-1)\right)~\right).
	\end{aligned}
\end{equation}
We can see here that if we replace the large deformation limit $(\frac{z_c}{z_*}\simeq 1)$ in the second line, the two incomplete functions cancel each other at leading order and the energy is zero. So we do not have any further information regarding the interquark potential energy in the large deformation limit. 

Expanding the incomplete gamma functions in the small deformation limit leaves us with
\begin{equation}
	\begin{aligned}
		E_{q\bar{q}}=\frac{R^2}{\pi z_* \alpha^\prime}  \sum_{n=0}^{\infty}&\frac{\Gamma(n+\frac{1}{2})}{2\sqrt{\pi}~\Gamma(n+1)}\exp{\left[2n\left(\frac{z_*}{z_0}\right)^2\right]}\times \bigg\{ \frac{2}{4n-1}
		\left(1-\left(\frac{z_c}{z_*}\right)^{4n-1}\right)\\
		&-\frac{4n-2}{4n+1}\left(\frac{z_*}{z_0}\right)^2
		\left(1-\left(\frac{z_c}{z_*}\right)^{4n+1}\right)+\frac{(1-2n)^2}{3+4n}\left(\frac{z_*}{z_0}\right)^4
		\left(1-\left(\frac{z_c}{z_*}\right)^{4n+3}\right)~\bigg\}.
	\end{aligned}
\end{equation}
Keeping the terms up to the same order as the separation distance gives 
\begin{equation}
	\begin{aligned}\label{EzeroT1}
		E_{q\bar{q}}&=\frac{R^2}{\pi z_c \alpha^\prime}+\frac{R^2}{\pi z_* \alpha^\prime}\bigg\{ -b_1+b_2\left(\frac{z_*}{z_0}\right)^2+b_3\left(\frac{z_*}{z_0}\right)^4
		-\left(\frac{z_*}{z_0}\right)^2 \left(\frac{z_c}{z_*}\right)\\
		&-\frac{1}{6}\left(\frac{z_c}{z_*}\right)^3
		-\frac{1}{3}\left(\frac{z_*}{z_0}\right)^2\left(\frac{z_c}{z_*}\right)^3-\frac{1}{2}\left(\frac{z_*}{z_0}\right)^4\left(\frac{z_c}{z_*}\right)^3+\frac{1}{10}\left(\frac{z_*}{z_0}\right)^2\left(\frac{z_c}{z_*}\right)^5+\frac{1}{5}\left(\frac{z_*}{z_0}\right)^4\left(\frac{z_c}{z_*}\right)^5\bigg\},
	\end{aligned}
\end{equation}
where the $b_i$ are some numerical constants given by
\begin{equation}\label{b_i}
	\begin{aligned}
		b_1&=\sum_{n=0}^{\infty}\frac{\Gamma(n+\frac{1}{2})}{\sqrt{\pi}~\Gamma(n+1)(1-4n)}=0.599,\\
		b_2&=\sum_{n=0}^{\infty}\frac{\Gamma(n+\frac{1}{2})(8n-1)}{\sqrt{\pi}~\Gamma(n+1)(4n-1)(4n+1)}=1.667,\\
		b_3&=\sum_{n=0}^{\infty}\frac{\Gamma(n+\frac{1}{2})(80n^2-8n-1)}{2\sqrt{\pi}~\Gamma(n+1)(4n-1)(4n+1)(4n+3)}=0.814.
	\end{aligned}
\end{equation}
Finally, replacing $z_*$ in the above expansion gives us the potential energy of the quark-antiquark pair in the high-energy and small-deformation limits as follow,
\begin{equation}\label{EzeroT2}
	\begin{aligned}
		E_{q\bar{q}}&=\frac{R^2}{\pi \alpha^\prime z_c}+\frac{R^2}{\pi \alpha^\prime l}\bigg\{-2a_1 b_1+\frac{a_1 b_2-a_2 b_1}{2a_1^2}\left(\frac{l}{z_0}\right)^2+
		\frac{a_1(a_1 b_3-a_3 b_1)+2 b_1 a_2^2 -a_1 a_2 b_2}{8 a_1^5}\left(\frac{l}{z_0}\right)^4
		-\left(\frac{l}{z_0}\right)^2 \left(\frac{z_c}{l}\right)\\ &+\bigg(-\frac{8a_1^3(a_1-2b_1)}{3}+\frac{4}{3}\left(a_2b_1-a_1^2+a_1(b_1+b_2-2a_2)\right)\left(\frac{l}{z_0}\right)^2\\
		&+\frac{1}{6a_1^3}\left(-3a_1^3+24b_1 a_2^2+2a_1(a_2^2-4a_3b_1-a_2 (b_1+b_2))+a_1^2(-4a_2-4a_3+b_1+2b_2+6b_3)\right)\left(\frac{l}{z_0}\right)^4\bigg)\left(\frac{z_c}{l}\right)^3\\
		&+\left(\frac{8a_1^3(a_1-2b_1)}{5}\left(\frac{l}{z_0}\right)^2+\frac{4}{5}\left(a_1^2-3a_2b_1+a_1(2a_2-b_1-b_2)\right)\left(\frac{l}{z_0}\right)^4\right)\left(\frac{z_c}{l}\right)^5\bigg\}. 
	\end{aligned}
\end{equation}
To better understand how the cutoff and high-energy corrections affect the potential energy, we substitute the numerical values of $a_i$ and $b_i$, and we get
\begin{equation}
	\begin{aligned}
		E_{q\bar{q}}&=\frac{R^2}{\alpha^\prime}\frac{0.318}{z_c}+V_{q\bar{q}}~,
	\end{aligned}
\end{equation}
where the first term is the rest mass of the quark and antiquark in the heavy probe meson with the correction due to the finite UV cutoff, and $V_{q\bar{q}}$ is the potential energy between the quark and antiquark pair given by
\begin{equation}\label{potentialzeroT}
	\begin{aligned}
		V_{q\bar{q}}&=\frac{R^2}{\alpha^\prime l}\bigg\{-0.228+0.348\left(\frac{l}{z_0}\right)^2+
		0.006\left(\frac{l}{z_0}\right)^4-0.318\left(\frac{l}{z_0}\right)^2\left(\frac{z_c}{l}\right)\\
		&+\left(0.109+0.333\left(\frac{l}{z_0}\right)^2+0.516\left(\frac{l}{z_0}\right)^4\right)\left(\frac{z_c}{l}\right)^3
		-\left(0.066\left(\frac{l}{z_0}\right)^2+0.309\left(\frac{l}{z_0}\right)^4\right)\left(\frac{z_c}{l}\right)^5\bigg\}. 
	\end{aligned}
\end{equation}


\item[$\bullet$]\textbf{potential energy at finite temperature}: 

In section \ref{subsec4-2}, we found \eqref{QCD_finitepotential} for the interquark potential energy at low temperature in the presence of $T\bar{T}$ deformation, in both the high-energy and small-deformation limits. In this appendix we review the detailed calculations that lead to that result. To this end, since we are not able to solve the distance expression \eqref{distance_finitetemp} analytically, we use the binomial expansion for the function $f(u)$ and get 
\begin{equation}
		l=2 z_{*} \sum_{k=0}^{\infty}\sum_{n=0}^{\infty}\frac{\Gamma(k+\frac{1}{2})\Gamma(k+n+1)}{\sqrt{\pi}\Gamma(k+1)^2 \Gamma(n+1)} f(z_*)^{k+\frac{1}{2}}\left(\frac{z_*}{z_H}\right)^{4n}
\int_{\frac{z_c}{z_*}}^{1} u^{4k+4n+2}~\exp{\left[(2k+1)(1-u^2)\left(\frac{z_*}{z_0}\right)^2\right]}~du~.
\end{equation}
Integrating the above expression produces the following series
\begin{equation}\label{lTA}
	\begin{aligned}
		l&=2 z_{*} \sum_{k=0}^{\infty}\sum_{n=0}^{\infty}\frac{\Gamma(k+\frac{1}{2})\Gamma(k+n+1)}{2\sqrt{\pi}\Gamma(k+1)^2 ~\Gamma(n+1)} f(z_*)^{k+\frac{1}{2}} \left(\frac{z_*}{z_H}\right)^{4n} ~\exp{\left[(2k+1)\left(\frac{z_*}{z_0}\right)^2\right]} \left(\frac{z_*}{z_0}\right)^{-4k-4n-3}\times\\
		&(1+2k)^{-2k-2n-\frac{3}{2}} \left\{\Gamma\left(\frac{3}{2}+2n+2k,\left(\frac{z_*}{z_0}\right)^2\left(\frac{z_c}{z_*}\right)^2~(1+2k)\right)-\Gamma\left(\frac{3}{2}+2n+2k,\left(\frac{z_*}{z_0}\right)^2~(1+2k)\right)\right\}.
	\end{aligned}
\end{equation}
 Now we can expand this equation for both the high-energy and small-cutoff limits, which yields 
\begin{equation}
	\begin{aligned}
		l&=2 z_{*} \sum_{k=0}^{\infty}\sum_{n=0}^{\infty}\frac{\Gamma(k+\frac{1}{2})\Gamma(k+n+1)}{2\sqrt{\pi}\Gamma(k+1)^2 ~\Gamma(n+1)} f(z_*)^{k+\frac{1}{2}} \left(\frac{z_*}{z_H}\right)^{4n} \bigg\{\frac{2}{3+4k+4n}+\frac{4(1+2k)}{(5+4k+4n)(3+4k+4n)}\left(\frac{z_*}{z_0}\right)^2\\
		&+\frac{8(1+2k)^2}{(7+4k+4n)(5+4k+4n)(3+4k+4n)}\left(\frac{z_*}{z_0}\right)^4 
		 +\frac{2(1+2k)}{5+4k+4n}\left(\frac{z_c}{z_*}\right)^{5+4n+4k}\left(\left(\frac{z_*}{z_0}\right)^2+(1+2k)\left(\frac{z_*}{z_0}\right)^4\right)\\
		 &-\frac{2}{3+4k+4n}\left(\frac{z_c}{z_*}\right)^{3+4n+4k} \left(1+(1+2k)\left(\frac{z_*}{z_0}\right)^2+\frac{1}{2}(1+2k)^2\left(\frac{z_*}{z_0}\right)^4\right)\bigg\}. 
	\end{aligned}
\end{equation}
Finally, the low-temperature limit of the interquark separation distance is
\begin{equation}\label{lzs}
	\begin{aligned}
		l&=2z_* \bigg\{	a_1 -\alpha_1 \left(\frac{z_*}{z_H}\right)^4 +\left(a_2 -\alpha_2 \left(\frac{z_*}{z_H}\right)^4\right)\left(\frac{z_*}{z_0}\right)^2 +\left(a_3 -\alpha_3 \left(\frac{z_*}{z_H}\right)^4\right)\left(\frac{z_*}{z_0}\right)^4 \\
		&-\frac{1}{3}\left(1 -\frac{1}{2}\left(\frac{z_*}{z_H}\right)^4\right)\left(1+\left(\frac{z_*}{z_0}\right)^2+\frac{1}{2}\left(\frac{z_*}{z_0}\right)^4\right)\left(\frac{z_c}{z_*}\right)^3 +\frac{1}{5}\left(1 -\frac{1}{2}\left(\frac{z_*}{z_H}\right)^4\right)\left(\left(\frac{z_*}{z_0}\right)^2+\left(\frac{z_*}{z_0}\right)^4\right)\left(\frac{z_c}{z_*}\right)^5\bigg\},
	\end{aligned}
\end{equation}
where $\alpha_i$ are the numerical coefficients which depend on the spacetime dimension,
\begin{equation}\label{alphai}
	\begin{aligned}
		\alpha_1&=\sum_{k=0}^{\infty}\frac{\Gamma(k+\frac{1}{2})}{\sqrt{\pi}~\Gamma(k+1)}\frac{4k+1}{32k^2+80k+42}=0.119,\\
		\alpha_2&=\sum_{k=0}^{\infty}\frac{\Gamma(k+\frac{1}{2})}{\sqrt{\pi}~\Gamma(k+1)}\frac{3(32k^3+80k^2+54k+11)}{(4k+3)(4k+5)(4k+7)(4k+9)}=0.275,\\
		\alpha_3&=\sum_{k=0}^{\infty}\frac{\Gamma(k+\frac{1}{2})}{\sqrt{\pi}~\Gamma(k+1)}\frac{2(2k+1)^2(80k^2+184k+69)}{(4k+3)(4k+5)(4k+7)(4k+9)(4k+11)}=0.331.
	\end{aligned}
\end{equation}
To obtain the expansion for the turning point, we solve this equation order by order in $z_*$ and therefore we have
\begin{equation}\label{zs_lowtemp}
	\begin{aligned}
		z_* &=\frac{l}{2a_1}\bigg\{1-\frac{a_2}{4a_1^3}\left(\frac{l}{z_0}\right)^2+\frac{3a_2^2-a_1 a_3}{16a_1^6}\left(\frac{l}{z_0}\right)^4+\frac{8a_1^2}{3}\left(\frac{zc}{l}\right)^3+\frac{2(a_1-a_2)}{3a_1}\left(\frac{l}{z_0}\right)^2\left(\frac{zc}{l}\right)^3 \\
		&+\frac{a_1^2+34a_2^2-6a_1(a_2+2a_3)}{12a_1^4}\left(\frac{l}{z_0}\right)^4\left(\frac{zc}{l}\right)^3-\frac{8a_1^2}{5}\left(\frac{l}{z_0}\right)^2\left(\frac{zc}{l}\right)^5-\frac{2(a_1+a_2)}{5a_1}\left(\frac{l}{z_0}\right)^4\left(\frac{zc}{l}\right)^5 \\
		& +\left(\frac{l}{z_H}\right)^4 \bigg[\frac{\alpha_1}{16a_1^5}+\frac{a_1 \alpha_2-6a_2 \alpha_1}{64a_1^8}\left(\frac{l}{z_0}\right)^2+\frac{21a_2^2 \alpha_1-2a_1 a_3 \alpha_1 -8a_1 a_2 \alpha_2+a_1^2\alpha_3}{256a_1^{11}}\left(\frac{l}{z_0}\right)^4 \\
		&-\frac{a_1-12\alpha_1}{12a_1^3}\left(\frac{zc}{l}\right)^3 
		-\frac{a_1^2+80 a_2\alpha_1-a_1(3a_2+12\alpha_1+16\alpha_2)}{48 a_1^6}\left(\frac{l}{z_0}\right)^2\left(\frac{zc}{l}\right)^3 \\
		&-\frac{a_1^3-696a_2^2\alpha_1+2a_1(9a_2^2+72a_2 \alpha_1+44a_3\alpha_1+140a_2\alpha_2)-2a_1^2(5a_2+2a_3+2\alpha_1+16\alpha_2+20\alpha_3)}{384a_1^9}\left(\frac{l}{z_0}\right)^4\left(\frac{zc}{l}\right)^3\\
		&+\frac{a_1-4\alpha_1}{20a_1^3}\left(\frac{l}{z_0}\right)^2\left(\frac{zc}{l}\right)^5+\frac{a_1^2-3a_1 a_2+16a_2 \alpha_1-4a_1(\alpha_1+\alpha_2)}{80a_1^6}\left(\frac{l}{z_0}\right)^4\left(\frac{zc}{l}\right)^5
		\bigg]\bigg\}.
	\end{aligned}
\end{equation}
Our next step is to calculate the potential energy between a quark-antiquark pair. To proceed, we expand $f(u)$ in \eqref{potential_finitetemp}, following the same perturbative method as before. We obtain
\begin{equation}
	E_{q\bar{q}}=\frac{R^2}{\pi \alpha^\prime z_*} \sum_{k=0}^{\infty}\sum_{n=0}^{\infty}\frac{\Gamma(k+\frac{1}{2})\Gamma(k+n)}{\sqrt{\pi}\Gamma(k)\Gamma(k+1)\Gamma(n+1)}f(z_*)^k \left(\frac{z_*}{z_H}\right)^{4n}\int_{\frac{z_c}{z_*}}^{1}~u^{4k+4n-2}
	\exp{\left[(2k+(1-2k)u^2)\left(\frac{z_*}{z_0}\right)^2\right]}~du~.
\end{equation}
The integral in this equation can be done, and the general form of the $q\bar{q}$ potential energy before applying any expansion reads
\begin{equation}\label{ET}
	\begin{aligned}
		E_{q\bar{q}}&=\frac{R^2}{\pi \alpha^\prime z_*} \sum_{k=0}^{\infty}\sum_{n=0}^{\infty}\frac{\Gamma(k+\frac{1}{2})\Gamma(k+n)}{2\sqrt{\pi}\Gamma(k)\Gamma(k+1)\Gamma(n+1)}f(z_*)^k \left(\frac{z_*}{z_H}\right)^{4n}
		\exp{\left[2k\left(\frac{z_*}{z_0}\right)^2\right]}\left(\frac{z_*}{z_0}\right)^{1-4k-4n}\times \\
		&(2k-1)^{\frac{1}{2}-2k-2n} \left\{\Gamma\left(-\frac{1}{2}+2n+2k,\left(\frac{z_*}{z_0}\right)^2\left(\frac{z_c}{z_*}\right)^2~(2k-1)\right)-\Gamma\left(-\frac{1}{2}+2n+2k,\left(\frac{z_*}{z_0}\right)^2~(2k-1)\right)\right\}.
	\end{aligned}
\end{equation}
The series expansion in the high-energy and small-cutoff limit of the potential gives
\begin{equation}
	\begin{aligned}
		E_{q\bar{q}}&=\frac{R^2}{\pi \alpha^\prime z_*} \sum_{k=0}^{\infty}\sum_{n=0}^{\infty}\frac{\Gamma(k+\frac{1}{2})\Gamma(k+n)}{2\sqrt{\pi}\Gamma(k)\Gamma(k+1) ~\Gamma(n+1)} f(z_*)^k \left(\frac{z_*}{z_H}\right)^{4n} \bigg\{\frac{2}{4k+4n-1}+\frac{2(8k+4n-1)}{(4k+4n-1)(4k+4n+1)}\left(\frac{z_*}{z_0}\right)^2 \\
		&+\frac{80k^2+16n^2+8k(8n-1)-1}{(4k+4n-1)(4k+4n+1)(4k+4n+3)}\left(\frac{z_*}{z_0}\right)^4
		-\frac{2}{4k+4n-1}\left(\frac{z_c}{z_*}\right)^{4n+4k-1} \left(1+2k\left(\frac{z_*}{z_0}\right)^2+2k^2\left(\frac{z_*}{z_0}\right)^4\right)\\ &+\frac{2(2k-1)}{4k+4n+1}\left(\frac{z_*}{z_0}\right)^2\left(\frac{z_c}{z_*}\right)^{4n+4k+1}\left(1+2k\left(\frac{z_*}{z_0}\right)^2\right)
		-\frac{(2k-1)^2}{4k+4n+3}\left(\frac{z_*}{z_0}\right)^4\left(\frac{z_c}{z_*}\right)^{4n+4k+3}\bigg\}. 
	\end{aligned}
\end{equation}
Keeping terms up to the order applicable to our analysis produces the following result for the potential 
\begin{equation}\label{EexpansionT}
	\begin{aligned}
		E_{q\bar{q}}&=\frac{R^2}{\pi \alpha^\prime z_c}+\frac{R^2}{\pi \alpha^\prime z_*}
		\bigg\{ -b_1 +b_2 \left(\frac{z_*}{z_0}\right)^2+b_3 \left(\frac{z_*}{z_0}\right)^4 -\left(\beta_1+\beta_2 \left(\frac{z_*}{z_0}\right)^2+\beta_3 \left(\frac{z_*}{z_0}\right)^4\right)\left(\frac{z_*}{z_H}\right)^4-\left(\frac{z_*}{z_0}\right)^2\left(\frac{z_c}{z_*}\right)\\
		&-\left(\frac{1}{6}+\frac{1}{3}\left(\frac{z_*}{z_0}\right)^2+\frac{1}{2}\left(\frac{z_*}{z_0}\right)^4\right)\left(\frac{z_c}{z_*}\right)^3+\left(\frac{1}{10}\left(\frac{z_*}{z_0}\right)^2+\frac{1}{5}\left(\frac{z_*}{z_0}\right)^4 \right)\left(\frac{z_c}{z_*}\right)^5 \\
		&+\left(\frac{z_*}{z_H}\right)^4\left( \left(\frac{1}{6}+\frac{1}{3}\left(\frac{z_*}{z_0}\right)^2+\frac{1}{3}\left(\frac{z_*}{z_0}\right)^4\right)\left(\frac{z_c}{z_*}\right)^3-\left(\frac{1}{10}\left(\frac{z_*}{z_0}\right)^2+\frac{1}{5}\left(\frac{z_*}{z_0}\right)^4 \right)\left(\frac{z_c}{z_*}\right)^5\right)\bigg\},
	\end{aligned}
\end{equation}
where the coefficients, which depend only on the spacetime dimension, are listed as follows
\begin{equation}\label{betai}
	\begin{aligned}
		\beta_1&=\sum_{k=0}^{\infty}\frac{\Gamma(k+\frac{1}{2})}{\sqrt{\pi}~\Gamma(k)}\frac{4}{(4k-1)(4k+3)}=0.299,\\
		\beta_2&=\sum_{k=0}^{\infty}\frac{\Gamma(k+\frac{1}{2})}{\sqrt{\pi}~\Gamma(k)}\frac{12(16k^2+8k-1)}{(4k-1)(4k+1)(4k+3)(4k+5)}=0.671,\\
		\beta_3&=\sum_{k=0}^{\infty}\frac{\Gamma(k+\frac{1}{2})}{\sqrt{\pi}~\Gamma(k)}\frac{2(704k^3+560k^2-68k-5)}{(4k-1)(4k+1)(4k+3)(4k+5)(4k+7)}=0.918.
	\end{aligned}
\end{equation}
To obtain the dependence of the potential energy on the theory parameters, we replace the perturbative result for $z_*$ into the above expression and we have 
\begin{equation}
	\begin{aligned}
		&E_{q\bar{q}}=\frac{R^2}{\pi \alpha^\prime z_c}
		+\frac{R^2}{\pi \alpha^\prime l}\bigg\{-2a_1 b_1+\frac{1}{2a_1^2}(a_1 b_2-a_2 b_1)\left(\frac{l}{z_0}\right)^2+
		\frac{1}{8 a_1^5}(a_1(a_1 b_3 - a_3 b_1- a_2 b_2)+2 b_1 a_2^2)\left(\frac{l}{z_0}\right)^4\\
		&-\left(\frac{l}{z_0}\right)^2\left(\frac{z_c}{l}\right)
		-\bigg(\frac{8}{3}(a_1^4-2a_1^3b_1)+\frac{4}{3}\left(a_1^2+2a_1a_2-b_1(a_1+a_2)-a_1 b_2\right)\left(\frac{l}{z_0}\right)^2
		-\frac{1}{6a_1^3}\bigg(2a_2^2(a_1+12b_1)-3a_1^3\\
		&-a_1^2(4a_2+4a_3-b_1-2b_2-6b_3)-2a_1(a_2b_1+4a_3b_1+a_2b_2)\bigg)\left(\frac{l}{z_0}\right)^4\bigg)\left(\frac{z_c}{l}\right)^3\\
		&+\left(\frac{8}{5}(a_1^4-2a_1^3b_1)\left(\frac{l}{z_0}\right)^2+\frac{4}{5}\left(a_1^2+2a_1a_2-a_1b_1-3a_2b_1-a_1b_2\right)\left(\frac{l}{z_0}\right)^4\right)\left(\frac{z_c}{l}\right)^5\\	
		&+\left(\frac{l}{z_H}\right)^4\bigg[\frac{1}{8a_1^4}(b_1 \alpha_1-a_1\beta_1)
		+\frac{1}{32a_1^7}(a_2(-4 b_1\alpha_1+3a_1 \beta_1)+a_1(b_2\alpha_1+b_1\alpha_2-a_1\beta_2))\left(\frac{l}{z_0}\right)^2\\
		&+\frac{1}{128a_1^{10}}(6a_2^2(b_1\alpha_1-2a_1\beta_1)+a_1a_2(-6b_2\alpha_1-6b_1\alpha_2+5a_1\beta_2)+a_1^2(3b_3\alpha_1+b_2\alpha_2+b_1\alpha_3+3a_3\beta_1-a_1\beta_3))\left(\frac{l}{z_0}\right)^4\\
		&+\bigg(\frac{1}{6a_1^2}(a_1^2-a_1b_1+8b_1\alpha_1-6a_1\beta_1+4a_1\alpha_1)
		+\frac{1}{24a_1^5}(-40a_2b_1\alpha_1+a_1(8b_1\alpha_1+a_2 b_1+18 a_2\beta_1+12b_2\alpha_1\\
		&+12b_1\alpha_2-4a_2\alpha_1)
		-a_1^2(b_1+b_2-2a_1-4\alpha_1-4\alpha_2+6\beta_1+10\beta_2))\left(\frac{l}{z_0}\right)^2
		-\frac{1}{192a_1^8}\bigg(4a_1^4+a_1^3(-8a_2-b_1-2b_2-6b_3\\
		&+8\alpha_2+8\alpha_3-6\beta_1-20\beta_2-28\beta_3)+a_1^2(6a_2b_1+6a_2b_2-24a_2\alpha_1+24a_3\alpha_1+144b_1\alpha_1+24b_2\alpha_1+96b_3\alpha_1-24a_2\alpha_2\\
		&+24b_1\alpha_2+32b_2\alpha_2+32b_1\alpha_3+60a_2\beta_1+96a_3\beta_1+100a_2\beta_2)-a_1(72a_2^2\alpha_1+48a_2b_1\alpha_1+160a_2b_2\alpha_1+168a_2b_1\alpha_2\\
		&+312a_2^2\beta_1)\bigg)\left(\frac{l}{z_0}\right)^4\bigg)\left(\frac{z_c}{l}\right)^3+\bigg(\frac{b_1+6\beta_1-a_1-4\alpha_1}{10a_1}\left(\frac{l}{z_0}\right)^2\\
		&+\frac{-4\alpha_1b_2-a_2(b_1+6\beta_1)+a_1(b_1+b_2+6\beta_1+10\beta_2)-2a_1^2-4a_1\alpha_1+4a_2\alpha_1-4a_1\alpha_2}{40a_1^4}\left(\frac{l}{z_0}\right)^4\bigg)\left(\frac{z_c}{l}\right)^5
		\bigg]\bigg\}. 
	\end{aligned}
\end{equation}
Replacing the values of the relevant numerical coefficients gives
\begin{equation}
	\begin{aligned}
		&E_{q\bar{q}}=0.318\frac{R^2}{\alpha^\prime z_c}
+V_{q\bar{q}},
	\end{aligned}
\end{equation}
and thus the potential energy of the $q\bar{q}$ system is
\begin{equation}
	\begin{aligned}
		&V_{q\bar{q}}=\frac{R^2}{\alpha^\prime l}\bigg\{-0.228+0.348\left(\frac{l}{z_0}\right)^2+
		0.006\left(\frac{l}{z_0}\right)^4
		-0.318\left(\frac{l}{z_0}\right)^2\left(\frac{z_c}{l}\right)\\
		&+\bigg(0.109+0.333\left(\frac{l}{z_0}\right)^2
		+0.516\left(\frac{l}{z_0}\right)^4\bigg)\left(\frac{z_c}{l}\right)^3
		-\left(0.066\left(\frac{l}{z_0}\right)^2+0.308\left(\frac{l}{z_0}\right)^4\right)\left(\frac{z_c}{l}\right)^5\\	
		&+\left(\frac{l}{z_H}\right)^4\bigg[-0.033
		+0.024\left(\frac{l}{z_0}\right)^2
		-0.018\left(\frac{l}{z_0}\right)^4+\bigg(-0.032
		+0.042\left(\frac{l}{z_0}\right)^2
		-0.174\left(\frac{l}{z_0}\right)^4\bigg)\left(\frac{z_c}{l}\right)^3\\
		&+\bigg(0.070\left(\frac{l}{z_0}\right)^2
		+0.205\left(\frac{l}{z_0}\right)^4\bigg)\left(\frac{z_c}{l}\right)^5
		\bigg]\bigg\} .
	\end{aligned}
\end{equation}
\end{enumerate}

\end{document}